\documentclass[%
aps,prd,
twocolumn,
preprintnumbers,
showkeys,superscriptaddress,
floatfix,
nofootinbib,nobibnotes
]{revtex4-2}

\usepackage{graphicx}
\usepackage{amsmath,amssymb,bm}
\usepackage{hyperref}
\usepackage[capitalise]{cleveref}
\usepackage{microtype}
\usepackage{color}
\usepackage{orcidlink}

\crefname{section}{Sec.}{Secs.}
\Crefname{section}{Section}{Sections}
\graphicspath{{./figs/}}
\hypersetup{
colorlinks=true, urlcolor=blue, citecolor=blue, linkcolor=blue,
pdfauthor={Riasat Sheikh, Sugumi Kanno, Robert Brandenberger},
pdftitle={Magnetic field amplification from an oscillating isotropic SU(2) condensate}
}

\begin{document}

\preprint{YITP-26-206,~KYUSHU-HET-401}

\title{Magnetic field amplification from an oscillating isotropic $\mathrm{SU}(2)$ condensate}

\author{Riasat Sheikh\,\orcidlink{0009-0007-1207-1358}}
\email{riasat.sheikh@phys.kyushu-u.ac.jp}
\affiliation{Department of Physics, Kyushu University, \\ 744 Motooka, Nishi-ku, Fukuoka, 819-0395, Japan}

\author{Sugumi Kanno\,\orcidlink{0000-0003-2986-2352}}
\email{kanno.sugumi@phys.kyushu-u.ac.jp}
\affiliation{Department of Physics, Kyushu University, \\ 744 Motooka, Nishi-ku, Fukuoka, 819-0395, Japan}
\affiliation{Quantum and Spacetime Research Institute, Kyushu University, \\ 744 Motooka, Nishi-ku, Fukuoka, 819-0395, Japan}
\affiliation{Yukawa Institute for Theoretical Physics, Kyoto University, \\ Kyoto, 606-8502, Japan}

\author{Robert Brandenberger\,\orcidlink{0000-0001-7194-5691}}
\email{rhb@physics.mcgill.ca}
\affiliation{Department of Physics, McGill University, \\ Montreal, QC, H3A 2T8, Canada}
\affiliation{Trottier Space Institute, Department of Physics, McGill University, \\ Montreal, QC, H3A 2T8, Canada}

\date{\today}

\begin{abstract}
  In this paper, we study the amplification of magnetic fields by an oscillating isotropic $\mathrm{SU}(2)$ condensate coupled directly to an Abelian gauge field $A_{\mu}$ through a kinetic mixing term $f(X^2)F_{\mu\nu}F^{\mu\nu}$ in the Lagrangian. The oscillation of the condensate leads to a periodic contribution to the Abelian kinetic term and generates tachyonic and Floquet instabilities. We show that these instabilities can transfer energy from the $\mathrm{SU}(2)$ condensate to the $\mathrm{U}(1)$ field. We study the effect of cosmic expansion and show that the instability bands move with time.  When applied to the $\mathrm{U}(1)$ of electromagnetism,  this leads to a possible mechanism for the generation of cosmological magnetic field. But a tension appears between obtaining wavelengths of cosmological scales and a magnetic field amplitude sufficiently large to explain observations. Note that the $\mathrm{SU}(2)$ condensate need not be the dominant matter source.  In the case that $A_{\mu}$ corresponds to the ordinary photon, conductivity, renormalization, and a UV-consistent completion would have to be taken into account.
\end{abstract}

\maketitle

\section{Introduction}

Magnetic fields are observed on galactic and intergalactic scales. They
are also suggested to exist in cosmic voids, but it is difficult to
generate them via a purely local astrophysical mechanism. Thus, the origin
of cosmic magnetic fields remains an important open problem in cosmology
\cite{Durrer:2013pga,Subramanian:2015lua,Vachaspati:2020blt}. One
well-known possibility is primordial magnetogenesis. In particular, the
conformal invariance of Maxwell theory can be broken \cite{Turner:1987bw}
by introducing a time-dependent gauge kinetic function, as in the
inflationary $I^2(\phi)F^2$ model \cite{Ratra:1991bn}. However, the
simplest models suffer from severe backreaction and strong-coupling
problems \cite{Demozzi:2009fu,Ferreira:2013sqa}. It is therefore
worthwhile to investigate different epochs and different source sectors
for the generation of magnetic fields.

An interesting possibility is to amplify magnetic fields at late times. In
\cite{Brandenberger:2025gks} it was proposed that a coherently oscillating
ultralight pseudoscalar dark-matter field could amplify electromagnetic
modes after recombination through the interaction $\phi F\widetilde F$
(see \cite{Garretson:1992vt, Field:1998hi, Frohlich:2000en,
Frohlich:2002fg, Joyce:1997uy, Boyarsky:2011uy} for earlier work on this
mechanism). The resonance, backreaction, and finite-time energy transfer
in this scenario have subsequently been studied
\cite{Brahma:2026fre,David:2026ysc}. Related models have also been
considered. For example, the pseudoscalar interaction can be replaced by a
scalar gauge-kinetic coupling $I(\phi)F^2$ \cite{Kamali:2026tgq}. More
recently, an oscillating isotropic $\mathrm{SU}(2)$ condensate $X$ has
been used to excite the Abelian field indirectly through a pseudoscalar
mediator \cite{Daniel:2026sik}.

The present paper studies the complementary direct channel,
\begin{equation}
  SU(2)\ {\rm condensate}\quad\xrightarrow{\ f(X^2)F^2\ }\quad U(1),
\end{equation}
without introducing a pseudoscalar mediator. It is well known that a homogeneous and isotropic non-Abelian configuration described by a time-dependent amplitude $Q$ can be constructed by identifying the internal $\mathrm{SU}(2)$ index with the spatial index \cite{Maleknejad:2011jw,Adshead:2012kp}. Coherent non-Abelian vector fields have also been studied in dark-sector and vector effective theories \cite{Gross:2015cwa,Aebischer:2022wnl}. Non-Abelian gauge fields have furthermore been considered in inflationary magnetogenesis. For example, part of an inflationary $\mathrm{SU}(2)_L$ sector may be converted into electromagnetism after electroweak symmetry breaking \cite{Brandenburg:2024awd}. This mechanism is different from the late-time direct kinetic coupling considered in this paper. To our knowledge, the resonance produced by an oscillating isotropic $\mathrm{SU}(2)$ condensate directly coupled to a parity-even Abelian kinetic function $f(X^2)F^2$ has not been studied. In our case, the nonlinear quartic oscillation of the condensate directly modulates the Abelian kinetic term and produces a Jacobi-elliptic periodic pump equation.

In this paper, we do not assume that the $\mathrm{SU}(2)$ condensate is
the cosmological dark matter. Our main analytic calculation is performed
in the quartic regime in which the mass $m$ of the condensate is smaller
than the effective interaction amplitude, $m\ll\gamma Y_{\rm amp}$ (where
$m$ and $Y$ are defined later). In this regime, the mass term can be
neglected \footnote{Note that the adaptation of our analysis to the case
of a large mass is straightforward.} and the energy density of the
condensate redshifts as radiation. We therefore regard the condensate as a
subdominant dark-sector source in a cosmological background determined by
the usual cosmological components. This interpretation is sufficient for
studying the production of the gauge field and does not require the source
sector to have a matter-like abundance or equation of state. The meaning
and normalization of the initial amplitude $Q_0$ are discussed in
\cref{app:Q0}.

In this work, we focus on the basic resonance mechanism. We investigate
what kind of instability is generated by the direct gauge-kinetic
coupling, how rapidly the unstable modes grow, when a strong transfer of
energy occurs, and how cosmic expansion changes the resonance. We do not
assume that the $\mathrm{U}(1)$ field necessarily corresponds to the
physical photon. It might also be a dark sector field. We discuss key
issues which need to be addressed before an application of our study to
the physical world. One of them is the question of the ultraviolet
interpretation of $f(X^2)$. For an application to the case when the
$\mathrm{U}(1)$ corresponds to electromagnetism, there is an issue
concerning the normalization of the kinetic function. While this issue is
easy to address, a more significant challenge is to take into account the
residual conductivity after recombination (see e.g. the revised version of
\cite{Brahma:2026fre}).

Some care is already needed in interpreting our benchmark value. First,
the operator $X^2$ and the explicit vector mass are naturally described in
a broken or unitary-gauge massive-vector effective theory, rather than in
an unbroken $\mathrm{SU}(2)$ gauge theory \cite{Aebischer:2022wnl}.
Second, if charged matter is minimally coupled to the $\mathrm{U}(1)$
field, canonical normalization leads to a time dependence of the fine
structure constant $\alpha$: $\alpha_{\rm eff}\simeq\alpha/f$. Taking the
benchmark value $r=7.5$ (see later for the definition of $r$) thus
produces an order-one variation of the electromagnetic normalization.
Hence, this benchmark value which we use in this analysis should not be
regarded by itself as a realistic one for the ordinary photon. Moreover,
if $f=1+cX^2/\Lambda^2+\cdots$ is interpreted only as the leading term of
a dimension-six expansion, the same benchmark value is outside the naive
$c=O(1)$ effective-theory regime. Nevertheless, we use $r=7.5$ because it
gives a clear example of strong resonance and allows us to study the
dynamics in detail.

Another important issue is the plasma after recombination. It has been
pointed out that plasma effects can suppress resonant photon production in
axion models \cite{Lee:1999ae}. Dark-photon models have also been proposed
in order to avoid the ordinary electric conductivity \cite{Choi:2018dqr}.
More recently, a strong suppression due to conductivity was found in a
related pseudoscalar scenario \cite{Sharma:2026hzp}. For this reason, in
the present paper we first study the intrinsic instability in vacuum. We
also write down the equation including conductivity, but a complete
calculation including the effects of conductivity is left for future work.

We find that the tachyonic resonance channel is open for sufficiently
large wavelengths. There is also a large primary narrow resonance
instability band, and a subdominant narrower second instability band. We
find that the transfer of energy from the $\mathrm{SU}(2)$ condensate to
the $\mathrm{U}(1)$ field is rapid. Starting from vacuum initial
conditions for the $\mathrm{U}(1)$ field and working in the limit when the
$\mathrm{SU}(2)$ condensate has a negligible mass, we solve the mode
equations in an expanding background analytically, check the motion of the
instability bands numerically, and relate the resonance scale to
cosmological wavelengths and to the value of the induced magnetic field.

The organization of the paper is as follows. In \cref{sec:setup}, we introduce
the effective setup and discuss the consistency conditions. In
\cref{sec:floquet}, we study the Floquet instability in a fixed background. In
\cref{sec:backreaction}, we estimate the linear-transfer time, compare it with the
exact finite-time growth, and study nonlinear energy transfer in finite
classical mode systems. In \cref{sec:expansion}, we discuss the effect of cosmic
expansion. In \cref{sec:physicalscales}, we relate the resonance scale to cosmological
wavelengths and estimate the magnetic energy budget. In \cref{sec:conductivity}, we
discuss residual conductivity and the phenomenological interpretation.
\Cref{sec:summary} is devoted to the regime hierarchy and possible extensions.
We summarize our results in \cref{sec:conclusions}. The interpretation and benchmark
dependence of $Q_0$ are discussed in \cref{app:Q0}.

\section{Physical setup}
\label{sec:setup}

\subsection{Effective massive-vector description}

We consider a $\mathrm{U}(1)$ gauge field $A_\mu$ coupled to a non-Abelian
vector field $X_\mu^a$ through a field-dependent kinetic function. Here,
$a$ denotes the $\mathrm{SU}(2)$ index. The action is taken to be
\begin{align}
  S=\int d^4x\sqrt{-g}\bigg[ & -\frac14 f(X^2)F_{\mu\nu}F^{\mu\nu}
  -\frac14X^a_{\mu\nu}X_a^{\mu\nu}\notag                           \\
                             & -\frac{m^2}{2}X^2\bigg].
  \label{eq:action}
\end{align}
with
\begin{equation}
  f(X^2)=1+g(X^2).
\end{equation}
Here,  $X_a^{\mu\nu}$ is the field strength of the $\mathrm{SU}(2)$ gauge field $X_{\mu}^a$ and is given by
\begin{align}
  X^a_{\mu\nu} = \partial_\mu X_{\nu}^a - \partial_\nu X_{\mu}^a - \gamma \epsilon^{abc} X_{\mu}^b X_{\nu,}^c \,
\end{align}
where $\gamma$ is the $\mathrm{SU}(2)$ coupling constant.

The kinetic coupling and the mass term involve the condensate $X^2\equiv
X_\mu^aX_a^{\mu}$, but this is not a gauge-invariant operator of an
unbroken local $\mathrm{SU}(2)$ theory. We hence regard the action as a
low-energy massive-vector or unitary-gauge effective description. For
example, a microscopic theory may contain a dark Higgs or another
symmetry-breaking sector, and the above action may arise after heavy
fields are integrated out or after a gauge is chosen.

A gauge-invariant effective theory of vector dark matter can contain
additional fields and different interactions \cite{Aebischer:2022wnl}. In
this paper, we do not specify such a UV completion.

For the explicit resonance calculation we take
\begin{equation}
  g(X^2)=\lambda X^2,
\end{equation}
where the coupling constant $\lambda$ has dimensions of inverse mass square and can be written as
\begin{equation}
  \lambda = c \Lambda^{-2}
\end{equation}
in terms of an energy scale $\Lambda$.

We work in the context of a spatially flat FLRW metric
\begin{equation}
  ds^2=a^2(\eta)\left(-d\eta^2+\delta_{ij}dx^idx^j\right)
\end{equation}
where $\eta$ is conformal time, $x^i$ are the comoving spatial coordinates, and $a(\eta)$ is the cosmological scale factor. To be consistent with spatial isotropy,  we consider the isotropic background
\begin{equation}
  X_0^a=0,\qquad X_i^a=\delta_i^a Q(\eta).
\end{equation}
Such a background cannot be constructed for a $\mathrm{U}(1)$ gauge theory. $\mathrm{SU}(2)$ is the simplest gauge group in which the spatial and internal group indices can be matched in the above way. For this background, the kinetic function becomes
\begin{equation}
  f(\eta)=1+3\lambda\frac{Q^2}{a^2}
  =1+3\lambda Y^2,\qquad Y\equiv\frac Qa.
  \label{eq:fQa}
\end{equation}

In the absence of the $\mathrm{U}(1)$ field, the equation of motion for
the homogeneous condensate equation is
\begin{equation}
  Q''+2\gamma^2Q^3+a^2m^2Q=0 \, .
  \label{eq:Qfull}
\end{equation}
If $Q$ dominates the energy density, then the correctly normalized Friedmann equation becomes
\begin{equation}
  {\cal H}^2=\frac{1}{2M_{\rm Pl}^2a^2}
  \left[Q'^2+\gamma^2Q^4+m^2a^2Q^2\right],
  \quad {\cal H}\equiv\frac{a'}a.
  \label{eq:FriedmannConformal}
\end{equation}
The mass coefficient in \cref{eq:FriedmannConformal} follows from $\rho_m=3m^2Q^2/(2a^2)$.

For the $\mathrm{U}(1)$ field we choose Coulomb gauge,
\begin{equation}
  A_0=0,\qquad \partial_i A_i=0,
\end{equation}
and define
\begin{equation}
  V_k=\sqrt f\,A_k.
\end{equation}
The canonical modes satisfy
\begin{equation}
  V_k''+\left[k^2-\frac{(\sqrt f)''}{\sqrt f}\right]V_k=0,
  \label{eq:mode}
\end{equation}
with pump
\begin{equation}
  P(\eta)=\frac{(\sqrt f)''}{\sqrt f}.
  \label{eq:pump}
\end{equation}
Note that the equation does not differentiate between the two different polarization states of the $\mathrm{U}(1)$ field.

\subsection{Physical picture of magnetic-field generation}
\label{sec:physicalpicture}

The physical mechanism can be understood directly from
\cref{eq:mode}. In the ordinary Maxwell theory, $f=1$, and the
transverse gauge modes in conformal time behave as harmonic oscillators
for all wavenumbers. This is the well-known reason why conformal expansion
alone does not efficiently produce electromagnetic fields
\cite{Ratra:1991bn,Durrer:2013pga}. In our model, however, the
$\mathrm{SU}(2)$ condensate oscillates. Consequently, $f=1+3\lambda
Q^2/a^2$ also oscillates, and the Abelian field modes acquire a
time-dependent effective frequency given by
\begin{equation}
  \omega_k^2(\eta)=k^2-P(\eta).
  \label{eq:omegaPhysicalPicture}
\end{equation}
When $P>k^2$, the effective square frequency becomes negative, $\omega_k^2<0$, and the modes undergo tachyonic growth. More generally, because $P$ is periodic, Floquet instability bands appear \footnote{The mathematics is identical to what occurs in inflationary reheating, where the oscillating inflaton condensate induces a parametric resonance in all fields which couple to it (\cite{Traschen:1990sw, Dolgov:1989us} for original articles and \cite{Allahverdi:2010xz,Amin:2014eta,Lozanov:2019jxc} for reviews). }.

Let $t_i$ denote the time when the instability sets in (this may be the
time when the condensate starts to oscillate after being frozen in by
Hubble friction at early times, or (in the case of the electromagnetic
field) the time of recombination after which plasma effects drop off). We
assume that at that time the $A_{\mu}(k)$ fields are in their quantum
vacuum state. In a semiclassical treatment, we start off the $A_{\mu}(k)$
fields with initial vacuum amplitude
\begin{equation}
  {\cal{A}}(k, t_i) = \frac{1}{\sqrt{2k}}\, .
\end{equation}
Through the Floquet instability, the oscillating condensate transfers energy to the unstable $\mathrm{U}(1)$ modes. The amplitude of the $Q$ condensate at the initial time will be denoted $Q_0$.

The connection to a magnetic field is immediate. In Coulomb gauge the
physical magnetic field is
\begin{equation}
  {\bm B}_{\rm phys}=\frac{1}{a^2}{\bm\nabla}\times{\bm A},
\end{equation}
so a transverse Fourier mode satisfies
\begin{equation}
  |B_{{\rm phys},k}|=\frac{k}{a^2}|A_k|
  =\frac{k}{a^2\sqrt f}|V_k|.
  \label{eq:BphysicalMode}
\end{equation}
The magnetic energy density can therefore be written directly in terms of the canonical modes,
\begin{equation}
  \rho_B=\frac{1}{2a^4}\sum_{\sigma}
  \int\frac{d^3k}{(2\pi)^3}\,k^2|V_{\sigma,k}|^2
  \label{eq:rhoBcanonical}
\end{equation}
where the index $\sigma$ runs over the two polarization states. For two degenerate transverse polarizations this gives
\begin{equation}
  \frac{d\rho_B}{d\ln k}=\frac{k^5}{2\pi^2a^4}|V_k|^2.
  \label{eq:rhoBspectrum}
\end{equation}
Therefore, apart from the usual $a^{-4}$ dilution, exponential growth of the canonical mode directly gives exponential growth of its magnetic-energy contribution. Since the interaction $f(X^2)F^2$ is parity even, the two $\mathrm{U}(1)$ helicities satisfy the same equation. Thus, unlike in the case of the pseudoscalar interaction $\phi F\widetilde F$, our mechanism does not generate magnetic helicity by itself.  For this reason, we do not assume a helical inverse cascade in order to move the magnetic power to larger scales. Instead, we directly relate the cosmological correlation length to the resonance band. Possible later plasma and MHD evolution is beyond the scope of this paper \cite{Subramanian:2015lua,Vachaspati:2020blt}.

\subsection{Electromagnetic normalization and EFT control}

If the $\mathrm{U}(1)$ is ordinary electromagnetism and charged matter
couples as $eJ^\mu A_\mu$, the slowly varying local canonical
normalization $A_\mu^{(c)}=\sqrt f A_\mu$ yields a time-dependent
effective fine structure constant
\begin{equation}
  \alpha_{\rm eff}\simeq\frac{\alpha}{f}.
  \label{eq:alphaeff}
\end{equation}
For the benchmark value $r\equiv3\lambda Q_0^2=7.5$ \footnote{We have chosen such a large value in order to be able to display the resonance easily. The narrow band resonance channels persist for much smaller values of $r$.}, the oscillation spans $1\leq f\leq1+r=8.5$, so the minimal interpretation would give
\begin{equation}
  0.118\lesssim\frac{\alpha_{\rm eff}}{\alpha}\leq1.
\end{equation}
Such an order-one variation is not acceptable for the ordinary photon if charged matter is minimally coupled. For applications to a dark $\mathrm{U}(1)$, such a large benchmark value would require embedding of the model in a UV completion. If we have in mind the $\mathrm{U}(1)$ of electromagnetism, we would require a UV completion which changes the relation between $f$ and the measured
electromagnetic coupling. Constraints on varying electromagnetic couplings
are discussed, for example, in Refs.~\cite{Beadle:2023flm,Ghosh:2025pbn}.

There is another important issue, namely the question whether the
effective field theory (EFT) could be under control. If
\begin{equation}
  f=1+c\frac{X^2}{\Lambda^2}+\cdots,
\end{equation}
then at the turning point of $Q$
\begin{equation}
  r=3c\left(\frac{Q_0}{\Lambda}\right)^2.
\end{equation}
For $r=7.5$ and $c=1$, we obtain $Q_0/\Lambda=\sqrt{2.5}\simeq1.58$. Hence,  for this benchmark value our ansatz cannot be consistently regarded as only the first term of a weakly coupled dimension-six expansion with an $O(1)$ Wilson coefficient. In the following analysis, we treat $f=1+3\lambda Y^2$ as a phenomenological kinetic function and study its strong modulation exactly.

\subsection{Analysis in the low mass limit}

The equation of motion for the condensate $Q$ is given in
\cref{eq:Qfull}. We consider the limit in which the mass term can be
neglected. This requires
\begin{equation}
  a m \ll \sqrt{2} \gamma Q_0 \, .
  \label{eq:quarticCondition}
\end{equation}
In this regime, the energy density of the homogeneous condensate is
\begin{equation}
  \rho_X=\frac{3}{2a^4}\left(Q'^2+\gamma^2Q^4\right),
\end{equation}
and the conformal quartic energy is conserved, so $\rho_X\propto a^{-4}$. Thus, if this component dominated the Universe, it would produce a radiation-like expansion. In our cosmological interpretation, however, the condensate can be strongly subdominant. The expansion of the Universe is then determined by the standard cosmological components.

For completeness, let us also mention the opposite hierarchy,
\begin{equation}
  a m \gg \sqrt{2} \gamma Q_0,
  \label{eq:massdomCondition}
\end{equation}
In this case, the condensate becomes a qualitatively different mass-dominated oscillator. This regime is not required for the source-condensate mechanism studied here, although it is an interesting extension. Vector-dark-matter models motivate the field content \cite{Gross:2015cwa,Aebischer:2022wnl}, but in this work we do not impose a dark-matter abundance condition.

\section{Fixed-background Floquet analysis}
\label{sec:floquet}

\subsection{Exact periodic background}

We first neglect the expansion and the mass term in order to study the
intrinsic resonance time scale. Thus, we set
\begin{equation}
  a=1,\qquad m=0.
  \label{eq:fixed}
\end{equation}
\Cref{eq:Qfull} reduces to
\begin{equation}
  Q''+2\gamma^2Q^3=0.
\end{equation}
The reduced Hamiltonian
\begin{equation}
  H_Q=\frac12Q'^2+\frac12\gamma^2Q^4
\end{equation}
is conserved. For initial conditions
\begin{equation}
  Q(t_i)=Q_0,\qquad Q'(t_i)=0,
\end{equation}
we obtain
\begin{equation}
  Q'^2=\gamma^2\left(Q_0^4-Q^4\right),
\end{equation}
and the exact solution
\begin{equation}
  Q(\eta)=Q_0\,\mathrm{cn}\!\left(\sqrt{2}\gamma Q_0\eta\,\bigg|\,\frac12\right).
  \label{eq:cn}
\end{equation}
The period of $Q$ is
\begin{equation} \label{pump}
  \eta_Q=\frac{4K(1/2)}{\sqrt{2}\gamma Q_0}
\end{equation}
Here $K(m)$ denotes the complete elliptic integral of the first kind, with elliptic parameter $m=1/2$. Since $f$ depends on $Q^2$, the pump field has half this period.

\subsection{Pump term and tachyonic region}

In the fixed-background approximation,
\begin{equation}
  f=1+3\lambda Q^2.
\end{equation}
Using
\begin{equation}
  P=\frac{f''}{2f}-\frac{(f')^2}{4f^2}
\end{equation}
and the background equation gives
\begin{equation}
  P(\eta)=\frac{3\lambda\gamma^2\left(Q_0^4-3Q^4-6\lambda Q^6\right)}{\left(1+3\lambda Q^2\right)^2}.
  \label{eq:Pexplicit}
\end{equation}
The pump is maximal near a zero crossing of $Q$,
\begin{equation}
  P_{\rm max}=3\lambda\gamma^2Q_0^4.
\end{equation}
Hence a mode can become tachyonic when
\begin{equation}
  k^2<P_{\rm max},\qquad k<\sqrt{3\lambda}\,\gamma Q_0^2.
  \label{eq:tachphysical}
\end{equation}

\subsection{Dimensionless Hill equation}

Let us take a closer look at the instability. We first define
dimensionless variables
\begin{equation}
  z=\sqrt{2}\gamma Q_0\eta,\qquad \kappa=\frac{k}{\sqrt{2}\gamma Q_0},\qquad r=3\lambda Q_0^2,
\end{equation}
as well as
\begin{equation}
  q(z)=\frac{Q}{Q_0},\qquad v_\kappa(z)=V_k(\eta).
\end{equation}
The background equation for the $\mathrm{SU}(2)$ condensate becomes
\begin{equation}
  q_{zz}+q^3=0,\qquad q_z^2=\frac12(1-q^4).
\end{equation}

With
\begin{equation}
  f(z)=1+rq^2(z) \, ,
\end{equation}
the mode equation, \cref{eq:mode}, takes the Hill form
\begin{equation}
  \frac{d^2v_\kappa}{dz^2}+\left[\kappa^2-p_r(z)\right]v_\kappa=0,
  \label{eq:Hill}
\end{equation}
where
\begin{equation}
  p_r(z)=\frac{r}{2}\frac{1-3q^4(z)-2rq^6(z)}{\left[1+rq^2(z)\right]^2}.
  \label{eq:pr}
\end{equation}
Its maximum is
\begin{equation}
  p_{r,\rm max}=\frac r2,
\end{equation}
so the condition for tachyonic instability becomes
\begin{equation}
  \kappa<\sqrt{\frac r2}.
  \label{eq:tachdless}
\end{equation}

Since \cref{eq:Hill} has a periodic coefficient, Floquet theory can
be applied. The solution may be written as
\begin{equation}
  v_\kappa(z)=e^{\mu_\kappa z}{\cal P}_\kappa(z),
\end{equation}
where ${\cal P}_\kappa$ is periodic with period $2K(1/2)$. The physical conformal-time growth rate is
\begin{equation}
  \mu_\eta=\sqrt{2}\gamma Q_0\mu_\kappa.
\end{equation}
For the benchmark value
\begin{equation}
  r=7.5,
\end{equation}
a numerical Floquet scan yields the following approximate values for the value $\kappa = \kappa_*$ where the Floquet exponent is maximal, and for the corresponding value $\mu_{\kappa, *}$ of the exponent:
\begin{equation}
  \kappa_*\simeq0.89,\qquad \mu_{\kappa,*}\simeq0.44.
  \label{eq:benchmarkfloquet}
\end{equation}
Since the maximal value of $\kappa$ in the tachyonic region is
\begin{equation}
  \kappa_{\rm tach}=\sqrt{7.5/2}\simeq1.94,
\end{equation}
the above leading resonance mode lies well inside the tachyonic interval.

\begin{figure}[t]
  \centering
  \includegraphics[width=\columnwidth]{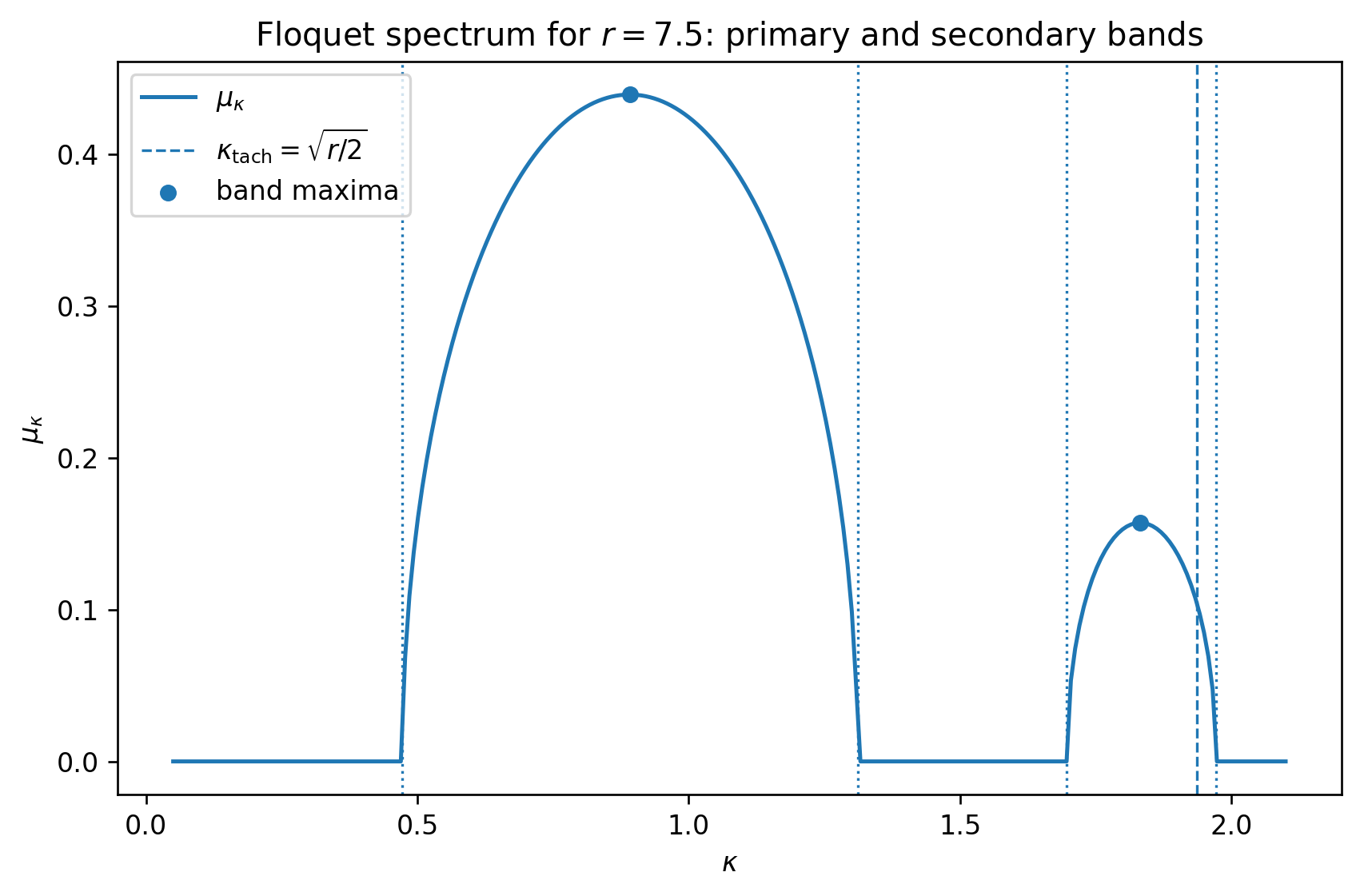}
  \caption{Floquet exponent for $r=7.5$. Dotted vertical lines delimit the primary and secondary instability bands defined by $|\mathrm{Tr}\,M|=2$; the dashed line marks the instantaneous tachyonic envelope $\kappa_{\rm tach}=\sqrt{r/2}$, and the points mark the maxima of the two bands.}
  \label{fig:floquetScan}
\end{figure}

The instability edges are defined by the neutral-stability condition
\begin{equation}
  |\mathrm{Tr}\,M(\kappa)|=2,
  \label{eq:edgeCriterion}
\end{equation}
where $M$ is the monodromy matrix over one pump period.  Numerically,  we find that the primary instability band containing the global maximum is
\begin{equation}
  0.47\lesssim\kappa\lesssim1.31,
  \qquad \Delta\kappa_1\simeq0.84,
  \label{eq:primaryband}
\end{equation}
(where $\Delta\kappa$ is the band width) with
\begin{equation}
  \kappa_{*,1}\simeq0.89,\qquad \mu_{*,1}\simeq0.44.
\end{equation}
A weaker secondary band is also present,
\begin{equation}
  1.70\lesssim\kappa\lesssim1.97,
  \qquad \Delta\kappa_2\simeq0.27,
  \label{eq:secondaryband}
\end{equation}
with maximum
\begin{equation}
  \kappa_{*,2}\simeq1.83,\qquad \mu_{*,2}\simeq0.16.
\end{equation}
The secondary band partly overlaps the instantaneous tachyonic region and partly extends beyond the boundary $\kappa_{\rm tach}=\sqrt{r/2}\simeq1.94$. Both instability bands and their maxima are shown in \cref{fig:floquetScan}. In the analytic estimate below, we first use only the primary-band width $\Delta\kappa_1$. Later, in the finite-mode nonlinear calculation, we also examine how the secondary band changes the energy transfer.

\section{Energy Transfer and Back-Reaction}
\label{sec:backreaction}

\subsection{One-primary-band analytic estimate of the energy transfer}

In this subsection we estimate the time scale of the energy transfer from
the $\mathrm{SU}(2)$ condensate to the $\mathrm{U}(1)$ field. Without
taking into account back-reaction (which will eventually shut off the
resonance) we compute the energy density in the $\mathrm{U}(1)$ quanta and
compute the time it takes for this energy to become comparable to the
initial energy in the $\mathrm{SU}(2)$ field. We can this the
``linear-transfer time''.

The fixed-background $\mathrm{SU}(2)$ energy density is
\begin{equation}
  \rho_Q=\frac32Q'^2+\frac32\gamma^2Q^4,
\end{equation}
which at a turning point becomes
\begin{equation}
  \rho_Q\simeq\frac32\gamma^2Q_0^4.
  \label{eq:rhoQ}
\end{equation}
The $\mathrm{U}(1)$ energy density in terms of the canonical modes is
\begin{equation}
  \rho_A=\frac12\sum_{\sigma=1}^2\int\frac{d^3k}{(2\pi)^3}
  \left[\left|V'_{\sigma,k}-\frac{f'}{2f}V_{\sigma,k}\right|^2+k^2|V_{\sigma,k}|^2\right].
  \label{eq:rhoA}
\end{equation}
Approximating the primary band by $k\to k_{*,1}$, $\mu_k\to\mu_{*,1}$, and width $\Delta k_1$, gives
\begin{equation}
  \rho_A^{\rm prod}(\eta)\sim\frac{k_{*,1}^3\Delta k_1}{2\pi^2}
  \left[e^{2\mu_{*,1}(z-z_i)}-1\right] \, ,
  \label{eq:rhoAprod}
\end{equation}
where vacuum initial conditions for the modes have been assumed. Using $k_{*,1}=\sqrt2\gamma Q_0\kappa_{*,1}$ and $\Delta k_1=\sqrt2\gamma Q_0\Delta\kappa_1$,  and dividing by $\rho_Q$,  yields
\begin{equation}
  \frac{\rho_A^{\rm prod}}{\rho_Q}\sim
  \frac{4\gamma^2}{3\pi^2}\kappa_{*,1}^3\Delta\kappa_1
  \left[e^{2\mu_{*,1}(z-z_i)}-1\right].
  \label{eq:ratio}
\end{equation}

A simple estimate for the linear-transfer time is obtained by setting the
right-hand side to unity, and we get
\begin{equation}
  z_{\rm lin}-z_i\simeq\frac{1}{2\mu_{*,1}}
  \ln\left[1+\frac{3\pi^2}{4\gamma^2\kappa_{*,1}^3\Delta\kappa_1}\right].
  \label{eq:zbr}
\end{equation}
For $\gamma=1$, $\kappa_{*,1}=0.8912$, $\mu_{*,1}=0.4394$, and $\Delta\kappa_1=0.8389$ this gives
\begin{equation}
  z_{\rm lin}\simeq2.96.
  \label{eq:zbrnum}
\end{equation}
We denote this time by $z_{\rm lin}$ in order to emphasize that \cref{eq:zbr} is only a linear one-band estimate. It should not be identified with a renormalized nonlinear backreaction time.

\subsection{Finite-time growth before one pump period}

\begin{figure}[t]
  \centering
  \includegraphics[width=\columnwidth]{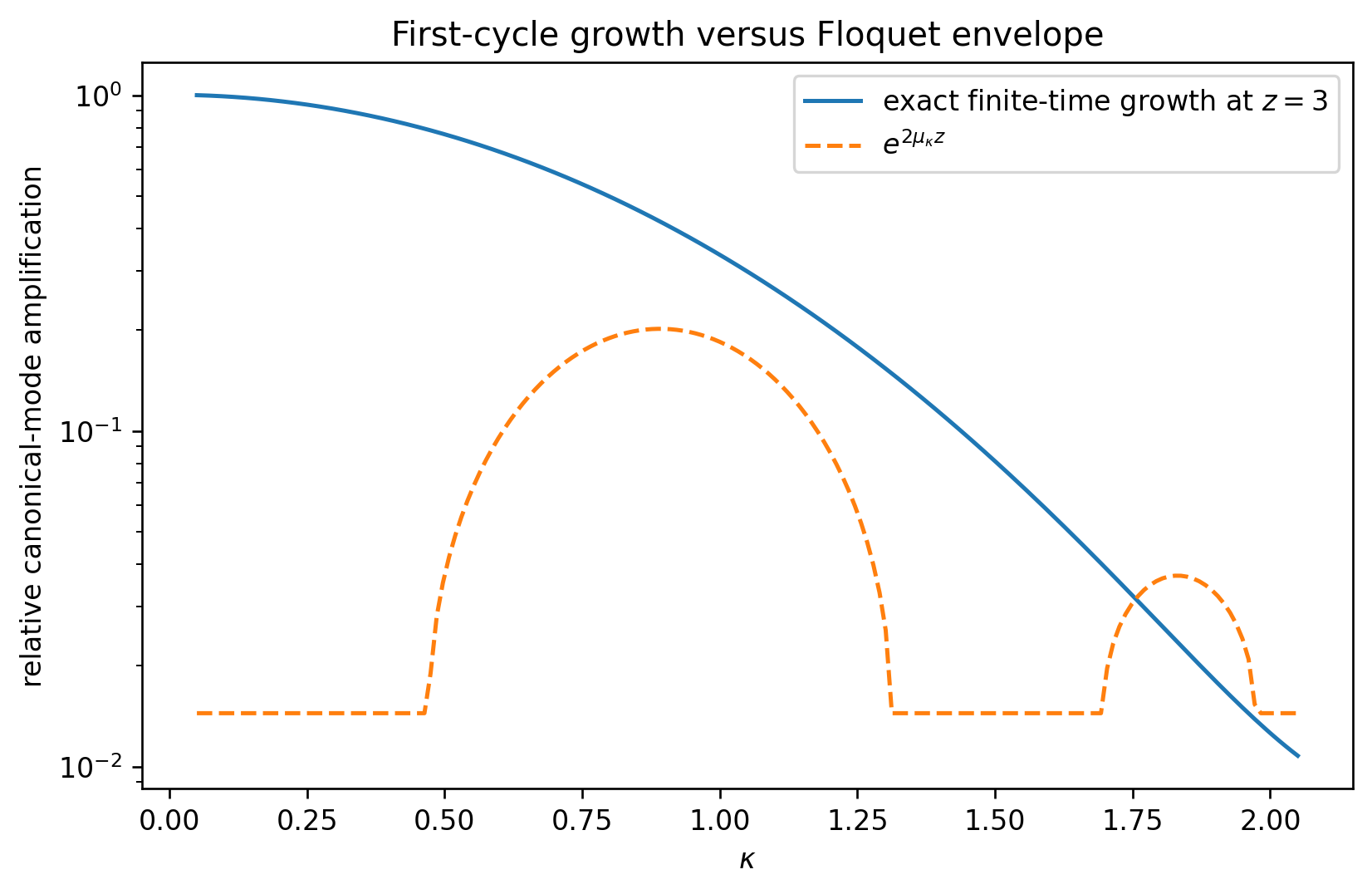}
  \caption{Exact finite-time canonical-mode amplification at $z=3$ compared with the stationary Floquet envelope. Since the nominal linear-transfer scale lies before one full pump period, the Floquet exponent organizes the instability bands but does not reproduce the first-cycle amplification point by point.}
  \label{fig:finiteFloquet}
\end{figure}

The pump period, which is half the condensate period in \cref{pump}, is
given in terms of the dimensionless time $z$ by
\begin{equation}
  T_z=\sqrt{2}\gamma Q_0\frac{\eta_Q}{2}=2K(1/2)\simeq3.71,
\end{equation}
Thus, the linear-transfer time estimated in \cref{eq:zbrnum} is reached before one full pump period. The Floquet exponent is defined from the evolution over repeated periods, and therefore it does not necessarily give the exact amplification during the first cycle. In \cref{fig:finiteFloquet}, we compare the exact linear evolution from the turning-point initial condition with the asymptotic envelope $e^{2\mu_\kappa z}$ at $z=3$. The amplification during the first pump period differs substantially from the asymptotic Floquet prediction. In particular, modes outside the Floquet instability bands can experience significant transient amplification.

For the benchmark mode $\kappa\simeq0.89$, the turning-point initial
condition gives $|v(z=3)|^2/|v(0)|^2\simeq29.2$, whereas the Floquet
estimate gives $e^{2\mu_*3}\simeq14.0$. If we change the initial phase of
the pump while keeping the initial instantaneous frequency positive, the
amplification varies from about $4.9$ to $29.2$ in a representative phase
scan. Hence, \cref{eq:zbr} should be regarded as a useful averaged
estimate, rather than an exact phase-independent result for the first
cycle.

\subsection{Including back-reaction}

We now report on a numerical study of the classical dynamics of our system
when including back-reaction effects of the produced $\mathrm{U}(1)$
quanta on the background condensate. A warning is that these calculations
provide a useful nonlinear diagnostic. However, they are based on a
discretization of the system involving a finite set of classical modes,
and the analysis should not be identified with a full
continuum-renormalized quantum-vacuum calculation.

We need to work with dimensionless variables. We set $Q_0=1$ (which can be
viewed as working in energy units in which $Q_0 = \Lambda$, and choose the
coupling constant $\gamma=1$ as our strong-resonance benchmark. Notice
that $\gamma$ cannot be removed from the physical energy-transfer problem,
as can be seen from \cref{eq:zbr} and \cref{sec:physicalscales}.
For our benchmark values, this yields $\lambda=r/3=2.5$ and
$z=\sqrt2\eta$.

We evolve
\begin{align}
  Q''+2Q^3-\lambda Q\,{\cal S}_A & =0,\label{eq:QbackNum}                         \\
  A_k''+\frac{f'}{f}A_k'+k^2A_k  & =0,\qquad f=1+3\lambda Q^2,\label{eq:AbackNum}
\end{align}
where $S_A$ is the back-reaction term which describes how the produced $\mathrm{U}(1)$ gauge field effects the dynamics of the $\mathrm{SU}(2)$ condensate. Its form is
\begin{equation}
  {\cal S}_A=2\sum_j n_j\left(|A_j'|^2-k_j^2|A_j|^2\right) \, ,
  \label{eq:sourceNum}
\end{equation}
where the sum is over all Fourier modes.  We add up the contributions of the Fourier modes shell by shell.  This implies that within each disjoint instability interval we use a discrete set $k_j$ of radial momentum, separated by $\Delta k$, where $\Delta k$ is the discretization scale. The number of modes in this band is $n_j=c_jk_j^2\Delta k/(2\pi^2)$, with $c_j=1$ in the interior and $c_j=1/2$ at an interval endpoint. The primary-band calculation uses 160 modes; when the secondary band is included, its mode number is chosen in proportion to its width, giving 213 modes in total. A resolution check with 80, 160, and 320 primary-band modes (and proportionally many secondary-band modes) gives for the time when half of the condensate energy has been transferred $z_{50}=2.64$ in all three cases to the displayed precision, while the relative total-energy drift stays below $10^{-14}$. This value of $z_{50}$ agrees well with what was estimated using the linearized analysis without back-reaction.

Note that the canonical variables are initialized as (where we denote the
initial time as $0$)
\begin{align}
  V_j(0)     & =\frac{\sqrt{s_E}}{\sqrt{2\omega_j}},\qquad
  V_j'(0)=-i\omega_jV_j(0),\nonumber                       \\
  \omega_j^2 & =k_j^2-P(0),
  \label{eq:vacinit}
\end{align}
where $s_E=1$ reproduces the instantaneous positive-frequency normalization and $s_E$ rescales the finite classical seed energy. We use $A_j=V_j/\sqrt f$; since $f'(0)=0$, $A_j'(0)=-i\omega_jA_j(0)$.

For each finite truncation we retain the finite initial seed contribution
in the equations of motion, which makes the discretized system exactly
energy conserving. The produced gauge energy is defined diagnostically by
\begin{equation}
  \rho_A^{\rm prod}(z)=\rho_A(z)-\rho_A(0).
  \label{eq:rhoAprodNum}
\end{equation}
Because $\rho_Q+\rho_A$ is conserved, the condition $\rho_A^{\rm prod}=\rho_Q$ is equivalent to transferring one half of the initial condensate energy into the gauge sector. It is therefore a useful finite-system transfer diagnostic.

An important point is that the value of this crossing time depends on the
finite-mode truncation. For $s_E=1$, the primary band alone has
$\rho_A(0)/\rho_Q(0)\simeq0.1$ and crosses $\rho_A^{\rm prod}/\rho_Q=1$ at
\begin{equation}
  z_{50}^{(1)}\simeq2.89.
\end{equation}
Adding the secondary band increases the finite initial gauge energy to $\rho_A(0)/\rho_Q(0)\simeq0.34$ and shifts the linear-transfer time to
\begin{equation}
  z_{50}^{(1+2)}\simeq2.64.
  \label{eq:zallbands}
\end{equation}
This shift is much larger than the numerical integration error. Therefore, the secondary instability band cannot be neglected in the nonlinear finite-mode calculation only because its Floquet exponent is smaller.

According to the renormalization prescription in quantum field theory, we
should subtract the initial energy $\rho_A(0)$ from $\rho_A(t)$ to obtain
the actual gauge field energy at the later time $t$. Doing this will not
have a large effect on the linear-transfer time.

\begin{table}[t]
  \caption{Seed-energy sensitivity with both instability bands included. $s_E$ multiplies the instantaneous positive-frequency seed energy. The final column gives the first time at which $\rho_A^{\rm prod}=\rho_Q$, equivalently 50\% transfer of the initial condensate energy in the finite conservative system.}
  \label{tab:seed}
  \begin{ruledtabular}
    \begin{tabular}{ccc}
      $s_E$  & $\rho_A(0)/\rho_Q(0)$ & $z_{50}$ \\
      \hline
      $1/16$ & 0.021                 & 6.524    \\
      $1/8$  & 0.042                 & 6.238    \\
      $1/4$  & 0.084                 & 5.143    \\
      $1/2$  & 0.168                 & 4.617    \\
      $1$    & 0.336                 & 2.637    \\
      $2$    & 0.672                 & 2.448
    \end{tabular}
  \end{ruledtabular}
\end{table}

\begin{figure}[t]
  \centering
  \includegraphics[width=\columnwidth]{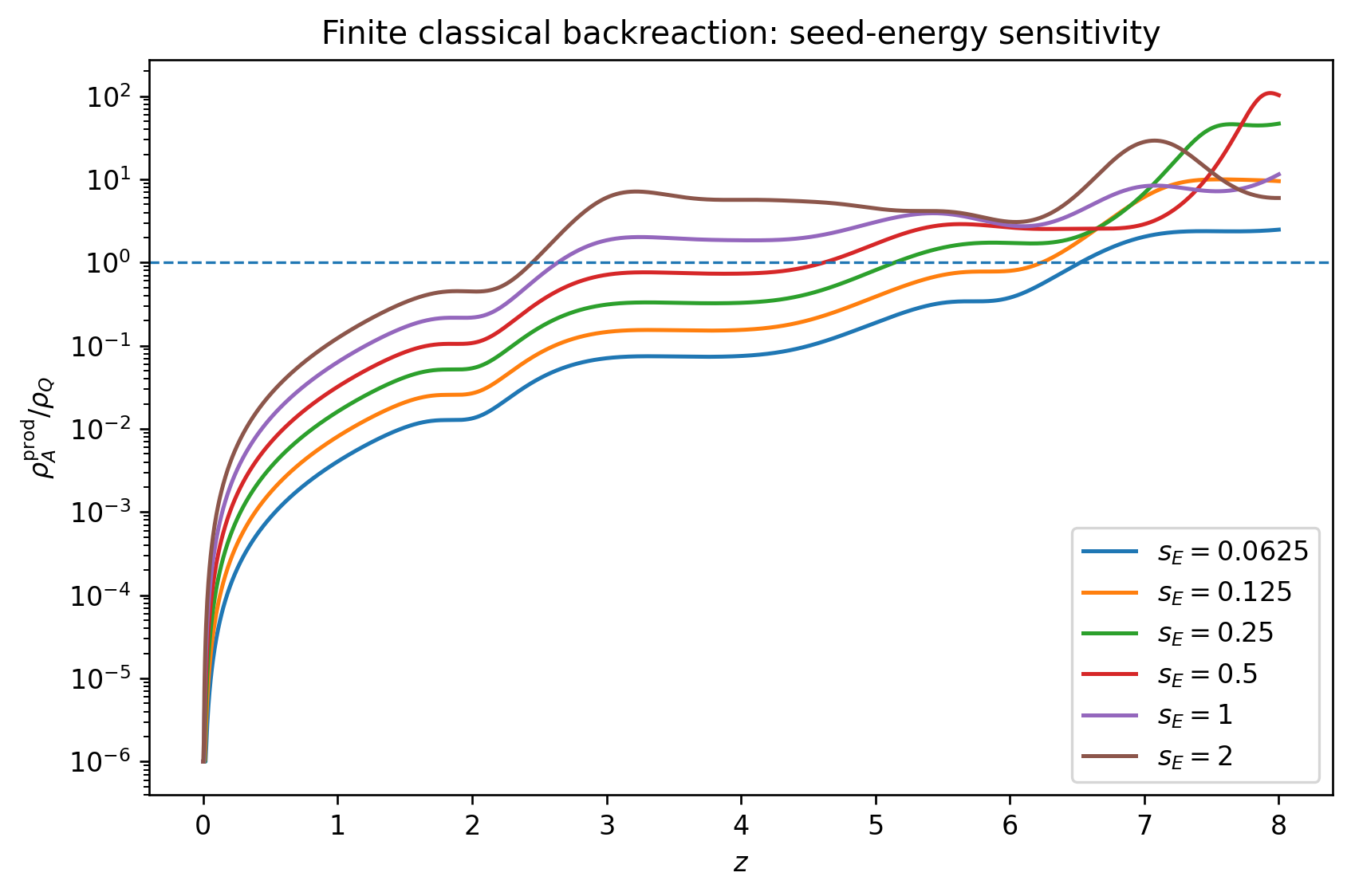}
  \caption{Time evolution of the ratio $\rho_A^{\rm prod}/\rho_Q$, including back-reaction from both the primary and secondary instability bands. The parameter \(s_E\) rescales the initial positive-frequency seed energy. The horizontal dashed line corresponds to the transfer of 50\% of the initial condensate energy to the \(U(1)\) field. For all values of \(s_E\) considered, this occurs within two pump periods.
  }
  \label{fig:seedSensitivity}
\end{figure}

The main lesson of the numerical analysis is that back-reaction does not
turn off the energy transfer from the $\mathrm{SU}(2)$ condensate to the
$\mathrm{U}(1)$ fields before a significant fraction of the energy has
been converted. A similar conclusion concerning the effects of
back-reaction was found in \cite{David:2026ysc} in the context of the
scenario of \cite{Brandenberger:2025gks}. However, we have not done a
complete back-reaction analysis since we have frozen out the fluctuations
in the $\mathrm{SU}(2)$ field.

\section{Cosmological expansion and a moving resonance band}
\label{sec:expansion}

We now consider the effect of cosmic expansion. If we assume that the
condensate is a subdominant source, the physical scale factor after
recombination is determined mainly by the standard cosmological
background, rather than by $\rho_Q$. Around recombination, the Universe is
approximately matter dominated. We use coordinates in which $a(t_*)=1$ at
the initial time $t_*$, and denote by $H_*$ the Hubble expansion rate at
that time. We can Taylor expand the scale factor about the initial time
and get
\begin{equation}
  a_{\rm ext}(t)\simeq\left[1+\frac32H_*(t-t_*)\right]^{2/3},
  \label{eq:aExternalMatter}
\end{equation}
A more precise cosmological calculation should of course use the full $\Lambda$CDM history. Nevertheless, it is useful to solve the hypothetical self-consistent quartic background, because this case can be treated analytically and clearly shows how the resonance band moves when $Q/a$ decreases. Over a sufficiently short interval, the two backgrounds have the same first-order form, $a=1+H_*\Delta t+\cdots$. They should, however, be distinguished when the resonance continues for a sizable fraction of the Hubble time.

The useful variables are the physical condensate amplitude
\begin{equation}
  Y(t)\equiv \frac{Q}{a},\qquad f=1+3\lambda Y^2,
\end{equation}
and cosmic time $t$, defined by $dt=a\,d\eta$. Rewriting \cref{eq:Qfull} in terms of $Y$ gives
\begin{equation}
  \ddot Y+3H\dot Y+
  \left(m^2+2H^2+\dot H\right)Y+2\gamma^2Y^3=0,
  \label{eq:Yphysical}
\end{equation}
where $H=\dot a/a$ \footnote{An overdot indicates a derivative with respect to $t$.}.  If $Y$ dominates the energy density, the  Friedmann equation is
\begin{equation}
  H^2=\frac{1}{2M_{\rm Pl}^2}
  \left[(\dot Y+HY)^2+\gamma^2Y^4+m^2Y^2\right].
  \label{eq:FriedmannPhysical}
\end{equation}
The Abelian field mode equation can likewise be written directly in physical time as
\begin{equation}
  \ddot A_k+\left(H+\frac{\dot f}{f}\right)\dot A_k
  +\frac{k^2}{a^2}A_k=0.
  \label{eq:Aphysical}
\end{equation}
We can see from this equation that expansion affects the resonance in three ways. First, the physical momentum $k/a$ is redshifted. Second, the physical condensate amplitude $Y=Q/a$ decreases which leads to a decrease in ${\dot{f}} / f$. Third, the Hubble term appears explicitly in \cref{eq:Aphysical}. In conformal time, the same effects are contained in the time dependence of $f$.

\subsection{Self-consistent quartic diagnostic background}

For the initial strong-resonance interval, we first set $m=0$, as in the
fixed-background calculation. In this case, an important simplification
occurs. Defining
\begin{equation}
  z=\sqrt{2}\,\gamma Q_0(\eta-\eta_i),\qquad q(z)=\frac{Q}{Q_0},
\end{equation}
the $Q$ equation remains
\begin{equation}
  q_{zz}+q^3=0,
\end{equation}
with the same Jacobi-elliptic solution and conserved relation
\begin{equation}
  q_z^2=\frac12(1-q^4)
\end{equation}
as in the fixed-background problem. Hence the conformal oscillation itself is not Hubble-damped in this variable; the expansion enters through the ratio $Q/a$.

The Friedmann equation is also exactly integrable in this approximation.
Using the conserved quartic energy in \cref{eq:FriedmannPhysical},
one obtains
\begin{equation}
  {\cal H}^2=\frac{\gamma^2Q_0^4}{2M_{\rm Pl}^2a^2} \, .
\end{equation}
Thus, choosing $a(\eta_i)=1$ and the expanding branch,
\begin{equation}
  a(z)=1+\epsilon z,
  \qquad
  \epsilon\equiv\frac{Q_0}{2M_{\rm Pl}}.
  \label{eq:azexact}
\end{equation}
Equivalently, in physical time,
\begin{equation}
  a(t)=\left[1+2H_i(t-t_i)\right]^{1/2},
  \qquad
  H_i=\frac{\gamma Q_0^2}{\sqrt{2}M_{\rm Pl}},
  \label{eq:atquartic}
\end{equation}
This is the expected radiation-like expansion when the quartic Yang--Mills condensate itself dominates the Friedmann equation. Therefore, \cref{eq:atquartic} should be regarded as a useful diagnostic solution, not as the physical scale factor around recombination in our subdominant-source interpretation. The latter is locally described by \cref{eq:aExternalMatter}, or more accurately by the full $\Lambda$CDM background. Both backgrounds agree at first order, $a=1+H\Delta t+\cdots$, and hence they become effectively identical when the resonance time is much shorter than the relevant Hubble time.

\subsection{Expanding pump and instantaneous Floquet problem}

The time-dependent kinetic function is now
\begin{equation}
  f(z)=1+r(z)q^2(z),\qquad
  r(z)\equiv\frac{r_0}{a^2(z)},\qquad r_0=3\lambda Q_0^2.
  \label{eq:rz}
\end{equation}
It is useful to introduce the dimensionless conformal Hubble rate
\begin{equation}
  h(z)\equiv\frac{a_z}{a}=\frac{\epsilon}{a(z)}.
\end{equation}
The canonical mode equation keeps the form
\begin{equation}
  \frac{d^2v_\kappa}{dz^2}+
  \left[\kappa^2-p_{\rm exp}(z)\right]v_\kappa=0,
  \label{eq:modeexpz}
\end{equation}
where the exact massless expanding pump can be written as
\begin{align}
  p_{\rm exp}(z)= & \;p_{r(z)}(q)
  -\frac{2h\,r\,q q_z\left(2+r q^2\right)}{\left(1+r q^2\right)^2}\notag           \\
                  & +\frac{h^2r q^2\left(3+2r q^2\right)}{\left(1+r q^2\right)^2},
  \label{eq:pexpExact}
\end{align}
with $r=r(z)$ and
\begin{equation}
  p_r(q)=\frac{r}{2}
  \frac{1-3q^4-2rq^6}{(1+rq^2)^2}
  \label{eq:prinstant}
\end{equation}
being the fixed-background pump evaluated at the instantaneous value of $r$. \Cref{eq:pexpExact} clearly separates the effects of expansion. The first term describes the slow change $r_0\rightarrow r(z)$, while the remaining terms are explicit corrections of order $h$ and $h^2$. Since $h\leq\epsilon=Q_0/(2M_{\rm Pl})$, these corrections are small when the condensate amplitude is well below the Planck scale.

At each zero crossing of $Q$, where $q=0$, the explicit $h$ corrections
vanish and
\begin{equation}
  p_{\rm exp,max}(z)=\frac{r(z)}{2}.
\end{equation}
Consequently the instantaneous tachyonic condition becomes
\begin{equation}
  \kappa^2<\frac{r(z)}{2}
  =\frac{r_0}{2a^2(z)}.
  \label{eq:tachexp}
\end{equation}
Therefore, unlike the fixed-background case, the tachyonic interval moves with time. As the Universe expands, it contracts toward smaller \emph{comoving} momenta. A fixed comoving mode $\kappa$ leaves the tachyonic region when
\begin{equation}
  a_{\rm exit}(\kappa)=\sqrt{\frac{r_0}{2\kappa^2}},
\end{equation}
which, using \cref{eq:azexact}, corresponds to
\begin{equation}
  z_{\rm exit}(\kappa)=\frac{1}{\epsilon}
  \left[\sqrt{\frac{r_0}{2\kappa^2}}-1\right].
  \label{eq:zexit}
\end{equation}
For $r_0=7.5$ and the leading fixed-background mode $\kappa_*=0.89$, this gives
\begin{equation}
  z_{\rm exit}(\kappa_*)\simeq\frac{1.18}{\epsilon}
  \simeq2.35\frac{M_{\rm Pl}}{Q_0},
\end{equation}
which is parametrically much larger than $z_{\rm lin}\simeq3$ whenever $Q_0\ll M_{\rm Pl}$. This demonstrates that including the expansion of space does not significantly change the efficiency of the resonant instability which we study here.

Thus, in an expanding Universe, the Floquet instability should be regarded
as a moving-band problem. To leading order in $\epsilon$, a fixed comoving
mode grows as
\begin{equation}
  v_\kappa(z)\propto
  \exp\left[\int^z dz'\,\mu_\kappa\!\left(r(z')\right)\right],
  \label{eq:movingFloquet}
\end{equation}
while it remains inside an instability band. This is analogous in spirit to moving-band analyses in other post-recombination resonance models \cite{David:2026ysc}, although the direction of the band drift is model dependent. In the present massless gauge-kinetic system the tachyonic boundary moves to smaller comoving $k$ because $r\propto a^{-2}$.

\subsection{Size of the expansion correction over the linear-transfer interval}

\Cref{eq:azexact} directly gives the fractional scale-factor
change at the analytic linear-transfer scale:
\begin{equation}
  \frac{\Delta a}{a_i}=\epsilon z_{\rm lin}
  =\frac{Q_0}{2M_{\rm Pl}}z_{\rm lin}.
  \label{eq:deltaa}
\end{equation}
For $z_{\rm lin}\simeq3$,
\begin{equation}
  \frac{\Delta a}{a_i}\simeq1.5\frac{Q_0}{M_{\rm Pl}}.
  \label{eq:deltaanum}
\end{equation}
This reproduces the earlier estimate $H_i\Delta\eta_{\rm lin}\sim1.5Q_0/M_{\rm Pl}$, but now it follows from the explicit solution for $a(z)$. The corresponding drift of the resonance parameter is
\begin{equation}
  \frac{r(z_{\rm lin})}{r_0}=\frac{1}{(1+\epsilon z_{\rm lin})^2}
  \simeq1-z_{\rm lin}\frac{Q_0}{M_{\rm Pl}},
  \label{eq:rdrift}
\end{equation}
so the fractional shift in the tachyonic cutoff is half as large in magnitude.

Since for the benchmark values of our papers used in previous sections the
resonance bands have a related width of the order $1$, we conclude from
the above that the energy transfer from the $\mathrm{SU}(2)$ condensate to
the $\mathrm{U}(1)$ gauge fields are minimally affected by taking into
account the expansion of space as long as $Q_0 \ll M_{pl}$.

\Crefrange{eq:deltaa}{eq:rdrift} describe the correction for
the self-consistent quartic background due to cosmological expansion, in
the case when the condensate itself dominates the energy density and
determines the matter source in the Friedmann equation. They are useful
for understanding the moving-band mechanism. However, they should not be
blindly applied in the case when the condensate is subdominant and we are
interested in the dynamics around the time of recombination. The
appropriate criterion for an externally specified cosmological background
is discussed in \cref{sec:physicalscales}.

\subsection{Direct numerical cross-check of the quartic expansion diagnostic}
\label{sec:numexp}

We next check these analytic results numerically by solving the expanding
background together with the $\mathrm{U}(1)$ modes, while keeping the
nonlinear feedback of the modes switched off. This calculation has two
purposes. First, we check whether the fixed-background spectrum remains
unchanged during the initial strong-resonance interval. Second, we
artificially increase $Q_0/M_{\rm Pl}$ to large values in order to make
the motion of the instability band clearly visible.

We integrate the equation for the condensate $q$, the Friedmann equation
and the equation for the $\mathrm{U}(1)$ modes:
\begin{align}
  q_{zz}+q^3                              & =0,                               \\
  a_z                                     & =\epsilon\sqrt{2q_z^2+q^4},\qquad
  \epsilon=\frac{Q_0}{2M_{\rm Pl}},                                           \\
  A_{\kappa,zz}+\frac{f_z}{f}A_{\kappa,z} & +\kappa^2A_\kappa =0,
  \qquad f=1+\frac{r_0q^2}{a^2},
  \label{eq:numexpSystem}
\end{align}
with $r_0=7.5$,  and initial conditions $q(0)=1$, $q_z(0)=0$, and $a(0)=1$.

The mode grid contains 160 equally spaced values in
$0.05\leq\kappa\leq2.30$. For every value of $\epsilon$ we impose the same
instantaneous positive-frequency state on the canonical mode
$v_\kappa=\sqrt f A_\kappa$ at $z=0$, so differences between runs are
caused by expansion rather than by different seeds. The equations are
evolved with an adaptive Runge--Kutta integrator with relative and
absolute tolerances $10^{-8}$ and $10^{-10}$ and maximum step $\Delta
z=0.01$. As an independent check, a monodromy-matrix scan of the
stationary Hill equation gives
\begin{equation}
  \kappa_*\simeq0.885,\qquad \mu_{\kappa,*}\simeq0.44,
  \label{eq:numFloquetCheck}
\end{equation}
in agreement with the values $\kappa_*\simeq0.89$ and $\mu_{\kappa,*}\simeq0.44$ used above.

\begin{figure*}[t]
  \centering
  \includegraphics[width=0.485\textwidth]{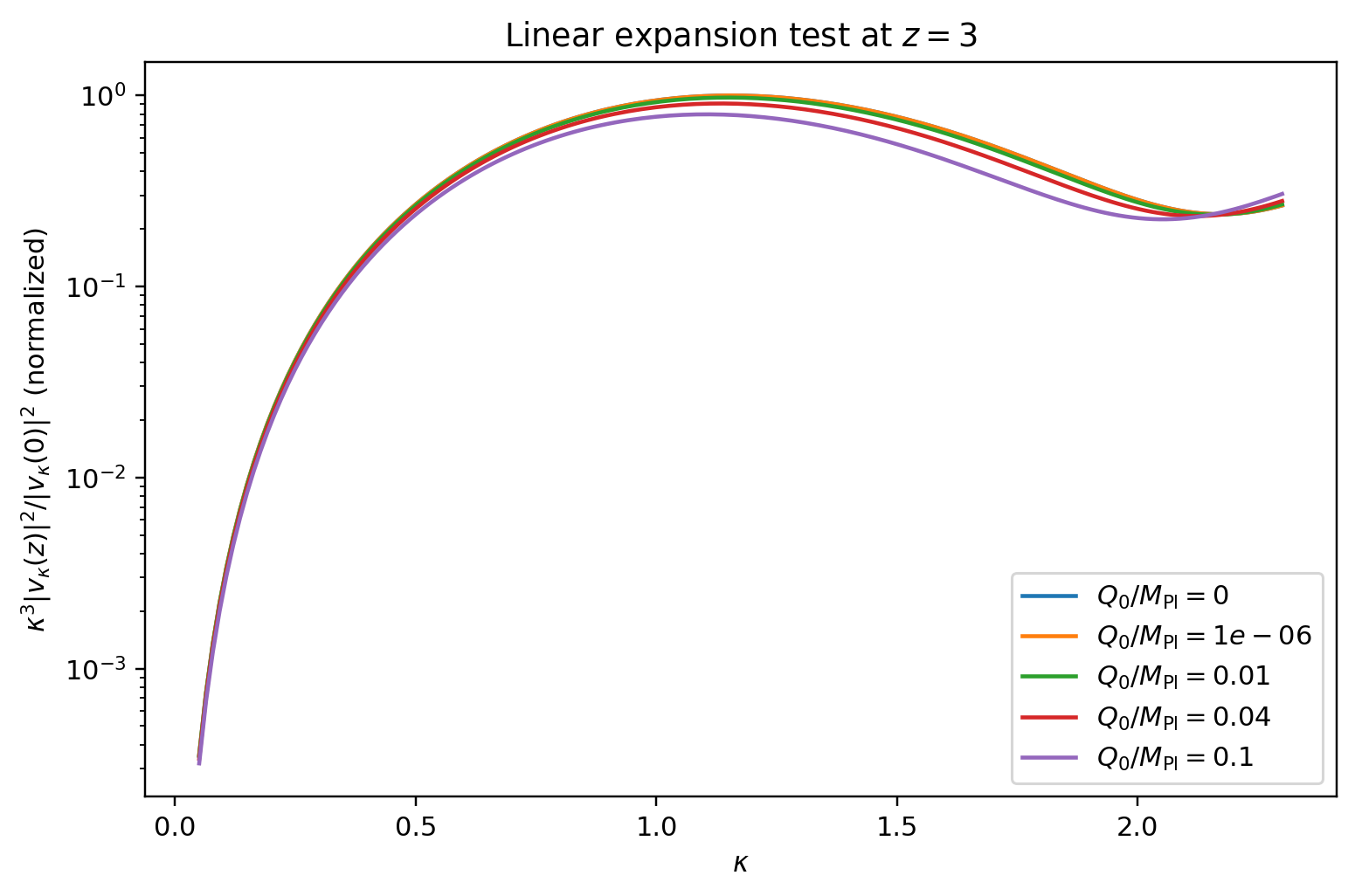}\hfill
  \includegraphics[width=0.485\textwidth]{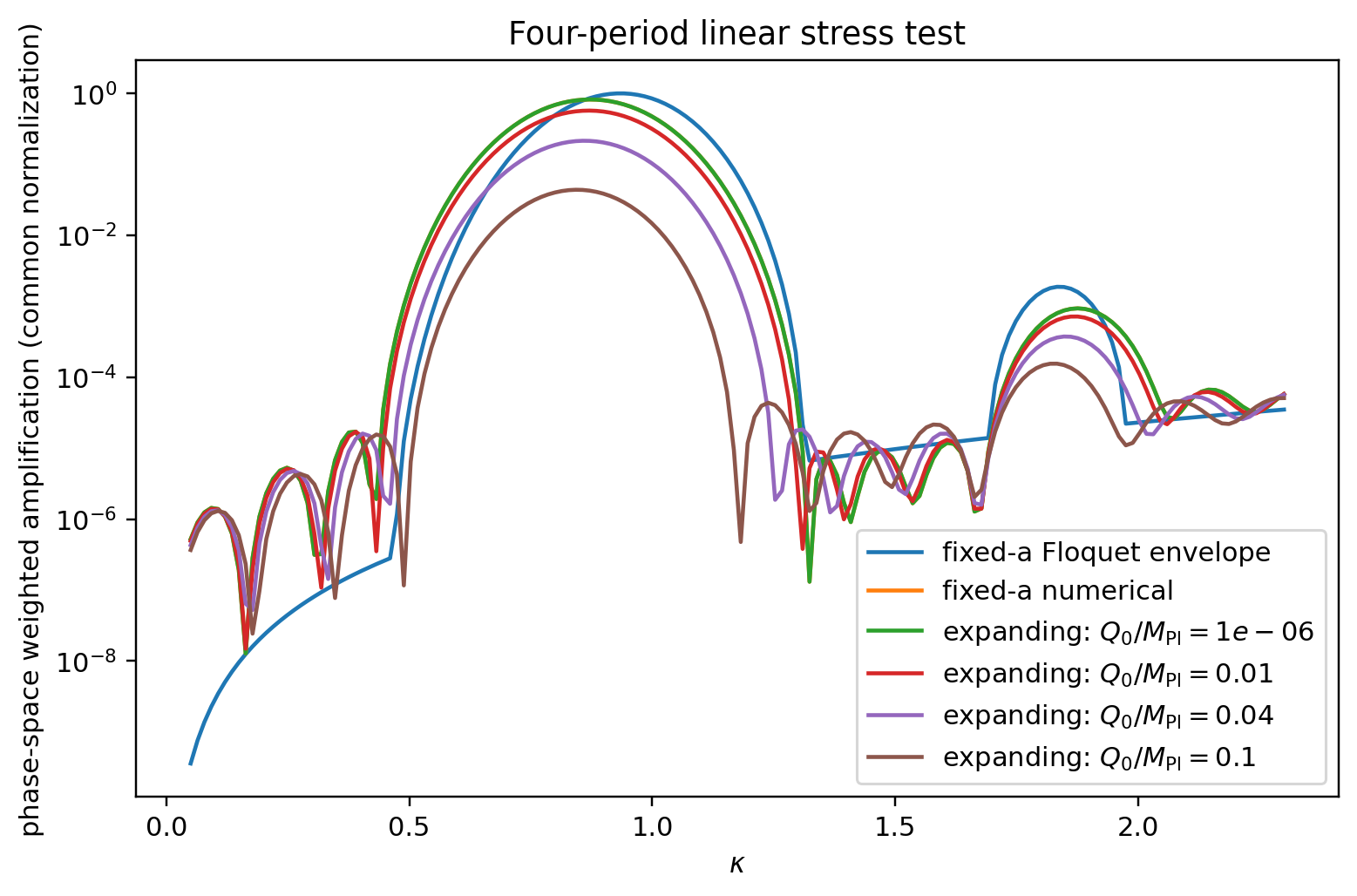}
  \caption{Direct numerical test of the self-consistent quartic expansion diagnostic in the linear gauge-field equations for $r_0=7.5$. \emph{Left:} phase-space-weighted canonical-mode amplification at $z=3$, normalized to the maximum of the fixed-$a$ curve. The $Q_0/M_{\rm Pl}=10^{-6}$ result lies on top of the fixed-background result, while deliberately large expansion parameters suppress and shift the spectrum. \emph{Right:} a four-pump-period linear stress test with nonlinear mode feedback intentionally disabled. The fixed-$a$ numerical result tracks the static Floquet envelope, whereas expansion progressively suppresses the resonance and shifts the dominant band as $Q_0/M_{\rm Pl}$ is increased. The long-time curves are diagnostics of band drift and should not be interpreted as physical nonlinear late-time evolution.}
  \label{fig:expansionNumerics}
\end{figure*}

The growth of the spectrum of $v$ over time is given by the
phase-space-weighted linear amplification
\begin{equation}
  {\cal P}_\kappa(z)\equiv
  \kappa^3\frac{|v_\kappa(z)|^2}{|v_\kappa(0)|^2}.
  \label{eq:Pkdiag}
\end{equation}
We use this quantity only as a diagnostic of the linear amplification. It is not a renormalized gauge-field energy density. The left panel of \cref{fig:expansionNumerics} shows ${\cal P}_\kappa$ at $z=3$, the strong-resonance dynamics benchmark. The $Q_0/M_{\rm Pl}=10^{-6}$ curve is visually indistinguishable from the fixed-$a$ result. \Cref{tab:expansionNumerics} quantifies the comparison. At this value the scale factor changes by only $1.5\times10^{-6}$, the amplification of the benchmark mode $\kappa=0.89$ differs by about $2\times10^{-6}$, and the maximum phase-space-weighted signal differs by about $3\times10^{-6}$. These runs isolate the self-consistent quartic expansion parameter; they are not a substitute for the cosmological wavelength matching of \cref{sec:physicalscales}.

\begin{table}[t]
  \caption{Numerical expansion diagnostic at $z=3$. The peak ratio is the maximum of ${\cal P}_\kappa$ divided by the corresponding fixed-background maximum, and $R_{0.89}$ is the canonical-mode amplification at $\kappa\simeq0.89$ divided by its fixed-background value.}
  \label{tab:expansionNumerics}
  \begin{ruledtabular}
    \begin{tabular}{c c c c}
      $Q_0/M_{\rm Pl}$ & $a(3)-1$           & peak ratio & $R_{0.89}$ \\
      \hline
      $10^{-6}$        & $1.5\times10^{-6}$ & 0.999997   & 0.999998   \\
      $10^{-2}$        & 0.015              & 0.975      & 0.981      \\
      $4\times10^{-2}$ & 0.060              & 0.908      & 0.929      \\
      $10^{-1}$        & 0.150              & 0.797      & 0.840      \\
    \end{tabular}
  \end{ruledtabular}
\end{table}

To expose the moving-band effect more clearly, the right panel of
\cref{fig:expansionNumerics} extends the \emph{linear} equations to
four pump periods, $z=4T_z\simeq14.83$, even though $z\simeq3$ is already
the nominal strong-resonance/linear-transfer scale for the benchmark. The
fixed-$a$ spectrum peaks at $\kappa\simeq0.871$ after phase-space
weighting, and follows the envelope constructed from the stationary
Floquet exponent. For $Q_0/M_{\rm Pl}=0.01$, $0.04$, and $0.10$, the
benchmark-mode amplification is reduced to approximately $0.69$, $0.26$,
and $0.05$ of the fixed-$a$ value, respectively. The weighted spectral
peak also moves to smaller comoving momentum, from $\kappa\simeq0.87$ to
$0.86$ and $0.84$ for the two largest stress-test values. Both trends
agree with \cref{eq:rz,eq:tachexp}: expansion decreases
$r(z)$, weakens the pump, and contracts the tachyonic region toward
smaller comoving $\kappa$.

The numerical calculation confirms that expansion can be neglected during
the initial strong-resonance interval when $Q_0/M_{\rm Pl}\ll1$. On the
other hand, if the resonance is slow enough, or if the scale factor
changes appreciably during the amplification, the fixed-background
approximation breaks down. In that case, the growth must be calculated
from the expanding mode equation instead of using a stationary Floquet
exponent.

\section{Physical Wavelength and Implications for the Cosmological Magnetic Field}
\label{sec:physicalscales}

So far we have often used $\gamma=1$ in order to study the dimensionless
dynamics. The physical resonance scale, however, is determined by the
product $\gamma Q_0$. If production occurs at cosmological redshift
$\mathcal Z_*$ and the local calculation is normalized to $a_*=1$, the
present wavelength of the leading mode is
\begin{equation}
  \lambda_0=\frac{2\pi(1+\mathcal Z_*)}{\sqrt2\,\gamma Q_0\kappa_*}.
  \label{eq:lambda0}
\end{equation}
For $\kappa_*=0.890$ this may be written as
\begin{align}
  \gamma Q_0\simeq & \;3.5\times10^{-26}\,{\rm eV}
  \left(\frac{1+\mathcal Z_*}{1100}\right)
  \left(\frac{0.890}{\kappa_*}\right)\nonumber                          \\
                   & \times\left(\frac{1\,{\rm Mpc}}{\lambda_0}\right).
  \label{eq:gammaQ0Mpc}
\end{align}
Thus, matching the resonance to a cosmological wavelength fixes the combination $\gamma Q_0$, not $Q_0$ alone. The consequences of choosing a particular value of $Q_0$ are discussed in \cref{app:Q0}. Since our interaction is parity even, we directly identify the cosmological wavelength with the resonance scale. In contrast to helical axion magnetogenesis, we do not assume an intrinsic magnetic helicity or a helical inverse cascade which moves the peak to larger length scales \cite{Subramanian:2015lua,Brandenberger:2025gks}.

The one-primary-band transfer scale remains
\begin{equation}
  z_{\rm lin}=\frac{1}{2\mu_*}
  \ln\!\left[1+\frac{3\pi^2}
  {4\gamma^2\kappa_*^3\Delta\kappa_1}\right],
  \label{eq:cosmo_zlin}
\end{equation}
so wavelength matching to small $\gamma$ can substantially lengthen the instability in dimensionless time. For a general externally specified cosmological background, the relevant expansion diagnostic is
\begin{equation}
  \delta_H\equiv H_*\Delta t_{\rm lin}
  \simeq\frac{H_*z_{\rm lin}}{\sqrt2\,\gamma Q_0}.
  \label{eq:externalHcriterion}
\end{equation}
At recombination we use, for orientation, $H_*\simeq5.15\times10^{-14}\,{\rm s}^{-1}$ from flat $\Lambda$CDM with Planck 2018 parameters \cite{Planck:2018vyg}. \Cref{eq:externalHcriterion}, rather than the self-consistent quartic estimate $Q_0/M_{\rm Pl}$, is the appropriate criterion when the source condensate is subdominant.

The above analysis is independent of whether the $\mathrm{U}(1)$ field is
a dark sector field or the $\mathrm{U}(1)$ of electromagnetism. If it is
the latter, we can ask whether it is possible to simultaneously obtain a
sufficiently large resonance length scale and a sufficiently large
amplitude. This is the issue we address in the following subsection,
neglecting plasma effects due to the residual ionization.

\subsection{Magnetic Field Amplitude}

The fraction of the condensate energy which flows into magnetic fields is
given by
\begin{equation}
  F_B\equiv\frac{\rho_{B,*}}{\rho_{Q,*}},
\end{equation}
where
\begin{equation}
  \rho_{Q,*}=\frac32\gamma^2Q_0^4.
  \label{eq:FBmain}
\end{equation}
Since $\rho_{B,*}=f_*B_*^2/2$, the value of the magnetic field on the scale of the resonance is
\begin{equation}
  B_*=\sqrt{\frac{3F_B}{f_*}}\,\gamma Q_0^2.
  \label{eq:BstarMain}
\end{equation}
The nonlinear calculations in \cref{sec:backreaction} determine the total gauge-sector transfer in finite classical systems,  and yield $F_B \sim 1$. However, they do not necessarily yield the value of $F_B$ after renormalization effects. Therefore, we keep $F_B$ as an explicit parameter.

For an order-of-magnitude estimate, let us suppose that after the
production epoch the kinetic function becomes approximately constant,
without further important amplification or damping. We also assume that
the magnetic field subsequently redshifts as $B\propto a^{-2}$. Then
\begin{equation}
  B_{0,\rm est}\simeq
  \sqrt{\frac{3F_B}{f_*}}\,
  \frac{\gamma Q_0^2}{(1+\mathcal Z_*)^2}.
  \label{eq:B0main}
\end{equation}
Eliminating $\gamma$ using \cref{eq:lambda0} shows that, at fixed target wavelength,
\begin{equation}
  B_{0,\rm est}\propto
  \sqrt{\frac{F_B}{f_*}}\,\frac{Q_0}{\lambda_0(1+\mathcal Z_*)}.
  \label{eq:BscalingMain}
\end{equation}
This relation shows an important tension in the model. In order to move the resonance to a long wavelength, the product $\gamma Q_0$ must be small. On the other hand, a larger source amplitude is needed to increase the available magnetic energy. We study this dependence more explicitly in \cref{app:Q0}, where several examples of a subdominant source are given.

We emphasize that \cref{eq:B0main,eq:BscalingMain} are
not predictions for the present magnetic field. A physical prediction
requires the magnetic fraction $F_B$, a continuum renormalization
prescription, the subsequent evolution of $f$, residual conductivity, the
duration of the production process, and later plasma and MHD evolution.
Here we use these relations only to express the resonance in cosmological
units and to identify interesting regions of parameter space for a more
complete analysis.

\section{Residual conductivity and phenomenological scope}
\label{sec:conductivity}

Until now, we have treated the produced $\mathrm{U}(1)$ modes as
propagating in vacuum. This approximation is useful for understanding the
intrinsic Floquet instability, but it is not valid for electromagnetism
immediately after recombination. Even a small residual ionization fraction
produces a finite electric conductivity. In pseudoscalar magnetogenesis,
it has long been known that conductivity can damp the gauge field
\cite{Lee:1999ae,Choi:2018dqr}. A recent calculation also shows that
conductivity can strongly suppress the post-recombination instability in
the parameter region studied there \cite{Sharma:2026hzp}.

For the gauge-kinetic coupling used here, the Maxwell equation in the
presence of a current is
\begin{equation}
  \nabla_\mu\!\left(fF^{\mu\nu}\right)=J^\nu.
  \label{eq:MaxwellCurrent}
\end{equation}
Adopting the usual Ohmic description of the transverse current and defining the comoving conductivity $\sigma_c\equiv a\sigma_{\rm phys}$, the Fourier modes in Coulomb gauge take, in the standard conformal-current convention,
\begin{equation}
  A_k''+\left(\frac{f'}{f}+\frac{\sigma_c}{f}\right)A_k'+k^2A_k=0.
  \label{eq:conductiveA}
\end{equation}
\Cref{eq:conductiveA} shows how conductivity changes the vacuum problem. The same time-dependent kinetic function which produces the resonance also changes the effective damping rate. A quantitative prediction therefore requires a self-consistent time evolution of the conductivity and a consistent treatment of the charged matter sector.  This issue has been studied in the revised version of \cite{Brahma:2026fre}, with the conclusion that a window for narrow band parametric resonance persists. We leave these issues for future work.

\section{Summary}
\label{sec:summary}

Let us summarize what can and cannot be concluded from the present
calculation. First, the linear vacuum theory clearly shows tachyonic and
Floquet instability bands, and the finite-time amplification can be
calculated. \Cref{eq:rhoBspectrum} also shows that the unstable
modes carry growing magnetic energy. Second, the finite classical mode
systems show nonlinear energy exchange. We found in
\cref{sec:backreaction} that the time scale for the transfer of energy
has a dependence on the number of instability bands included and on the
initial seed normalization. It is an interesting question how this time
compares to what would be obtained in a full quantum calculation which
correctly includes renormalization effects. Third, in the case that the
$\mathrm{U}(1)$ is regular electromagnetism, the question whether a
magnetic field of observable strength is produced after recombination
depends on effects of the residual conductivity, the allowed variation of
the electromagnetic normalization, the UV interpretation of the
interaction, and the later plasma and MHD evolution. Moreover, since our
interaction is parity even, there is no intrinsic helicity. Thus, we
cannot make use of a helical inverse cascade \cite{Subramanian:2015lua}.
These problems require additional physics beyond the analysis of this
paper. \\

\subsection{Approximations and Extensions}

It is useful to summarize the three approximations used in our analysis.
First, the fixed-background linear equations determine the Floquet
instability bands and the exact finite-time growth of the modes. Second,
the finite classical mode sums include nonlinear energy exchange at $a=1$.
These systems conserve energy exactly, but the transfer time depends on
the mode truncation and on the seed, as shown by our tests. Therefore,
this time should not be identified with a renormalized quantum-vacuum
result. Third, in \cref{sec:expansion} we include the massless scale
factor analytically and numerically, while keeping the gauge modes linear.

As a next step, it would be interesting to combine cosmic expansion with
the nonlinear band-resolved source and the Friedmann equation. In such a
calculation, the physical and comoving energy densities, as well as the
scale-factor dependence of the backreaction source, should be derived
directly from the action. The fixed-$a$ source term cannot simply be
inserted into an expanding calculation. A continuum treatment would
furthermore require a consistent renormalization of the gauge stress
tensor and of the source.

We also emphasize that the mass-dominated regime is qualitatively
different from the quartic solution. The present Jacobi-elliptic
background applies for $m\ll\gamma Y_{\rm amp}$, whereas $m\gg\gamma
Y_{\rm amp}$ gives a qualitatively different oscillator:
\begin{align}
  m\ll\gamma Y_{\rm amp} & :\quad \text{quartic condensate},\nonumber \\
  m\gg\gamma Y_{\rm amp} & :\quad \text{mass-dominated condensate}.
\end{align}
Around the crossover $m\sim\gamma Y_{\rm amp}$, the resonance bands can move, which may have interesting phenomenological consequences. Since we treat $Q$ as a subdominant source rather than as dark matter, however, the mass-dominated regime is an extension of the present analysis and is not required for the consistency of the cosmological background.
\\

\section{Discussion and Conclusions}
\label{sec:conclusions}

In this paper, we have studied the direct gauge-kinetic resonance of a
$\mathrm{U}(1)$ field produced by an oscillating isotropic
$\mathrm{SU}(2)$ condensate. The basic mechanism is simple. The
oscillating condensate makes $f(X^2)$ time dependent. This produces a
periodic effective frequency for the canonical $\mathrm{U}(1)$ modes and,
during part of the oscillation, the frequency becomes tachyonic. As a
result, the unstable modes are amplified and their magnetic energy grows
according to \cref{eq:rhoBspectrum}. Our interaction is a direct
parity-even coupling, and in this sense the mechanism is different from
scenarios which make use of a chiral coupling such as pseudoscalar $\phi
F\widetilde F$ models, scalar gauge-kinetic models, inflationary
$\mathrm{SU}(2)$ conversion scenarios, and recent $\mathrm{SU}(2)$ models
in which the Abelian field is excited through an intermediate pseudoscalar
\cite{Brandenberger:2025gks,Kamali:2026tgq,Brandenburg:2024awd,Daniel:2026sik}.

Our main results are summarized as follows. First, without including the
expansion of space, and in the regime in which the mass can be neglected,
the condensate is described by a Jacobi-elliptic oscillator and the
canonical Abelian modes satisfy a Hill equation. For the benchmark value
$r=7.5$ of the coupling constant, the condition $|\mathrm{Tr}\,M|=2$ gives
a primary Floquet instability band which is (in terms of the dimensionless
momentum variable) $0.47\lesssim\kappa\lesssim1.31$, with the maximum
wavenumber and corresponding Floquet exponent given by
$(\kappa_*,\mu_*)\simeq(0.89,0.44)$. We also find a weaker secondary band
at $1.7\lesssim\kappa\lesssim1.97$, whose maximum Floquet exponent is
about $0.16$. Using only the primary band, we estimate the linear
energy-transfer time scale (again in dimensionless units) as $z_{\rm
lin}\simeq2.96$. Since this time is shorter than one pump period, the
exact amplification during the first cycle depends on the initial phase.
We performed a numerical study involving a finite number of classical
modes including the nonlinear energy exchange with the condensate. These
systems conserve energy very accurately, but the energy exchange time
depends slightly on the number of modes included in the analysis. For
example, adding the secondary band changes the crossing from $z\simeq2.89$
to $z\simeq2.64$. Hence, these calculations yield only an order of
magnitude for what would be obtained in a full renormalized quantum-vacuum
backreaction calculation.

We also solve for the dynamics in an expanding background analytically
(neglecting the effects of the mass of the condensate), check the motion
of the instability bands numerically, relate the resonance scale to
cosmological wavelengths and (in the case that the $\mathrm{U}(1)$ is
regular electromagnetism) the magnetic energy budget. In this case,
relating the resonance to a cosmological wavelength fixes the combination
$\gamma Q_0$, where $\gamma$ is the $\mathrm{SU}(2)$ coupling constant and
$Q_0$ is the initial amplitude of the condensate. Together with the
magnetic energy budget, this leads to a tension between obtaining
resonance at sufficiently long wavelengths and obtaining a sufficiently
large magnetic-field amplitude. The dependence on the value of $Q_0$,
including examples with TeV-scale amplitudes, is discussed in
\cref{app:Q0}.

There are several important points which remain to be addressed before
this mechanism can be regarded as a complete model of magnetogenesis. If
the $\mathrm{U}(1)$ field is the ordinary photon, the benchmark value
$r=7.5$ implies an order-one variation of the electromagnetic coupling
under the minimal normalization. The same benchmark value is also outside
a naive weakly coupled dimension-six expansion with an $O(1)$ Wilson
coefficient. In addition, the residual conductivity after recombination
may strongly affect the amplification (see e.g. the revised version of
\cite{Brahma:2026fre}).

Our robust result is therefore the existence and characterization of the
direct non-Abelian gauge-kinetic resonance, including its finite-time
growth, nonlinear energy transfer in finite classical systems, and the
motion of the instability bands due to expansion, assuming an initial
vacuum state of the $\mathrm{U}(1)$ fields. There are many applications to
dark sector physics, but a complete model requires a UV-consistent
interaction, and a viable dark-$\mathrm{U}(1)$ interpretation. For
applications to the $\mathrm{U}(1)$ of electromagnetism, the effects of
conductivity, the renormalized magnetic spectrum, and the subsequent
plasma and MHD evolution would need to be considered.

\section*{Acknowledgments}
S.\ K. was supported by the Japan Society for the Promotion of Science (JSPS) KAKENHI Grant No. JP24K21548.  RB is supported in part by NSERC (Canada) and by funds from a Distinguished James McGill Professorship.


\appendix
\crefalias{section}{appendix}
\crefalias{subsection}{appendix}

\section{Role and benchmark dependence of the condensate amplitude $Q_0$}
\label{app:Q0}

The amplitude $Q_0$ specifies the initial condition of the homogeneous
$\mathrm{SU}(2)$ condensate. It is not determined by the recombination
temperature. In our interpretation, it is also not fixed by a dark-matter
abundance condition. For an order-of-magnitude example one may choose
$Q_0\sim T_{\rm rec}$ (in the case of $\mathrm{SU}(2)$ coupling constant
of the order 1 this choice corresponds to the energy density in the
condensate being of the order of the total dark matter density at the time
of recombination). But there is no reason to regard this value as
preferred. in a more general setup. We therefore keep $Q_0$ as a free
source-amplitude parameter, subject to the resonance condition, the
available energy, and the effective-theory consistency conditions
discussed below.

\begin{figure*}[t]
  \centering
  \includegraphics[width=0.485\textwidth]{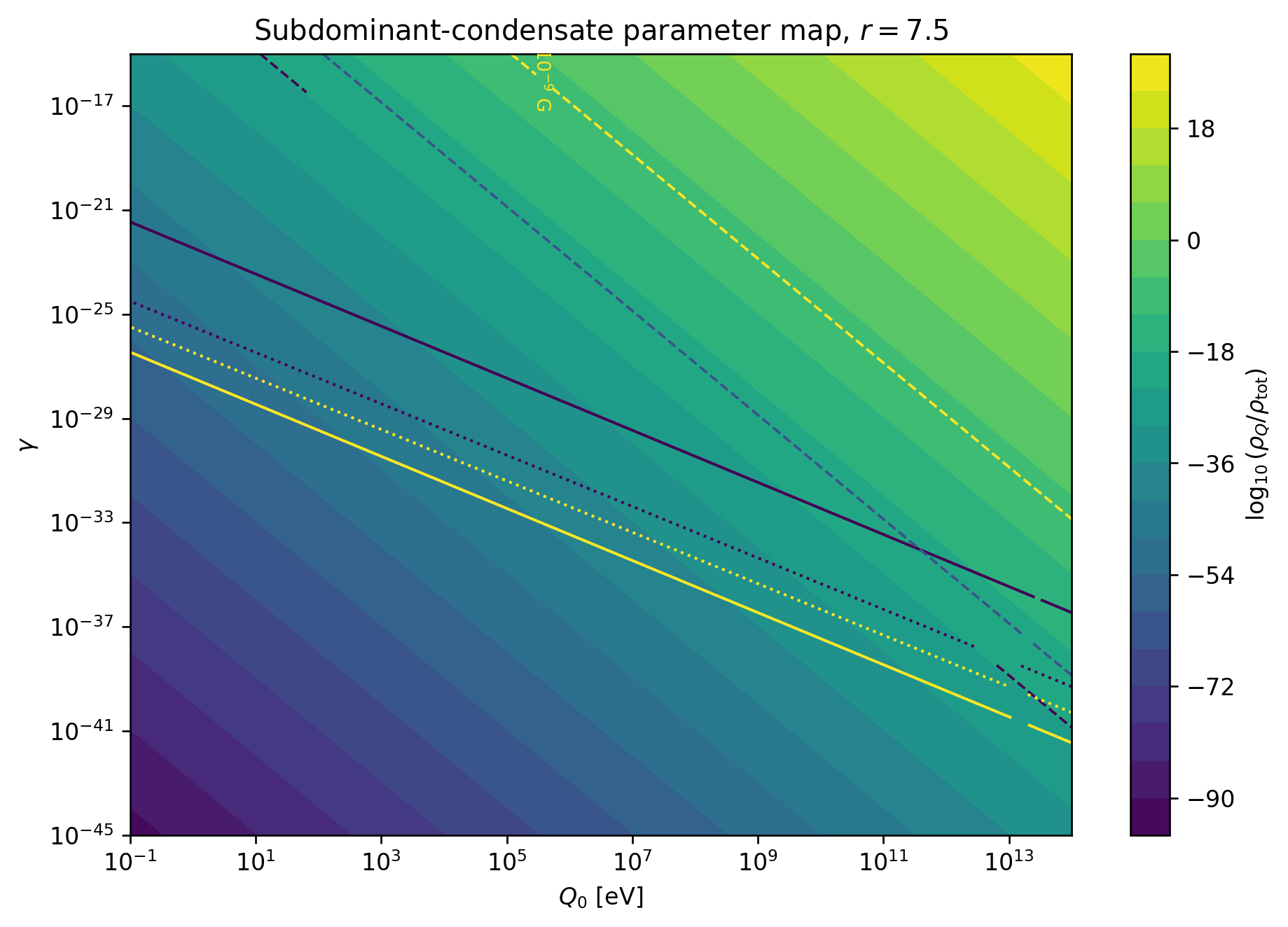}\hfill
  \includegraphics[width=0.485\textwidth]{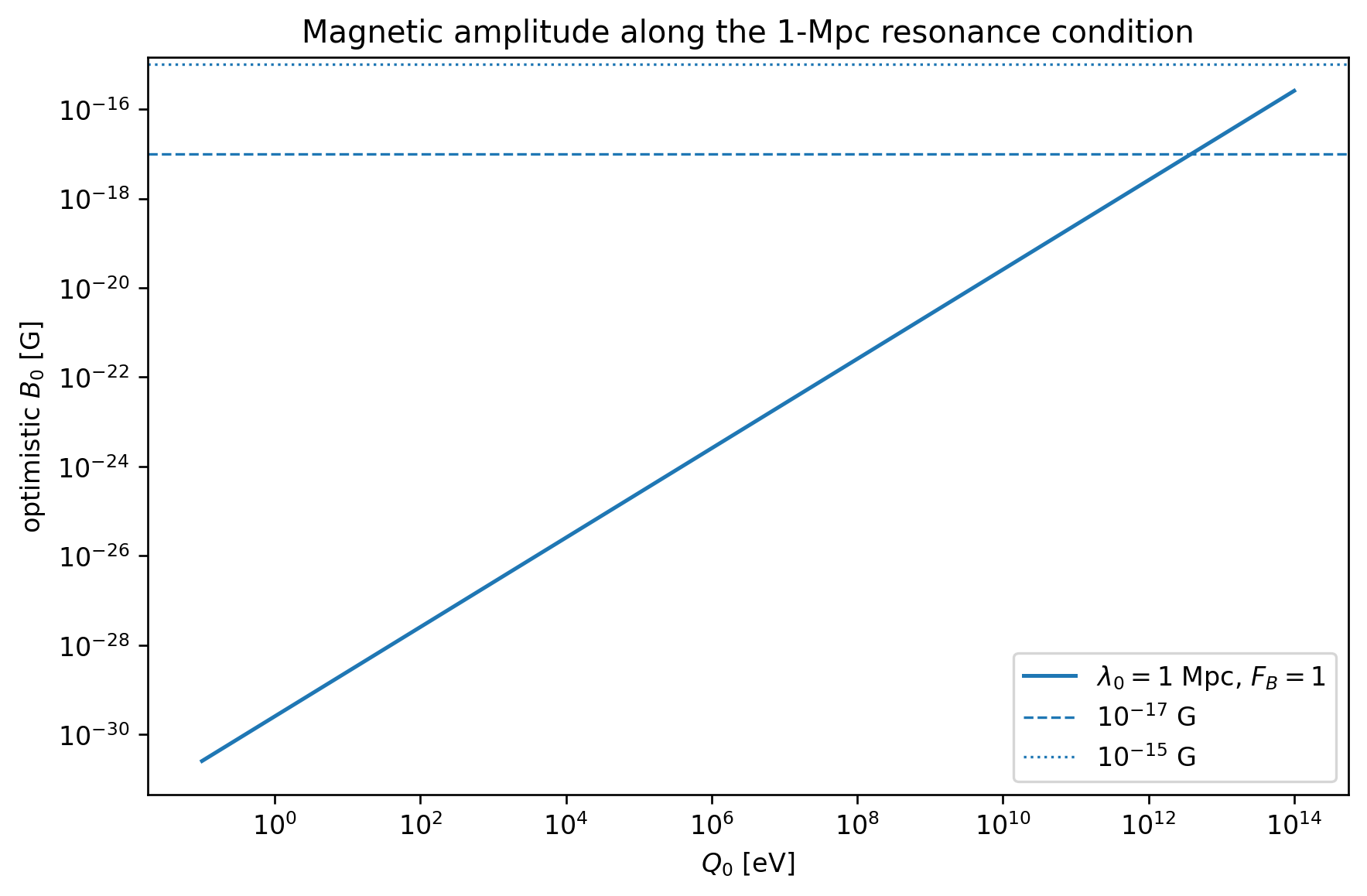}
  \caption{$Q_0$ dependence in the subdominant-source interpretation. \emph{Left:} parameter map in the $(Q_0,\gamma)$ plane at $r=7.5$; the color scale shows $\log_{10}(\rho_Q/\rho_{\rm tot})$, with contours for representative present wavelengths, optimistic magnetic amplitudes, and expansion duration. \emph{Right:} optimistic present magnetic-field estimate along the $\lambda_0=1\,{\rm Mpc}$ trajectory for $F_B=f_*=1$. Keeping $r$ fixed while varying $Q_0$ changes $\lambda$ according to \cref{eq:app_lambdaQ0}, so both panels describe a benchmark family rather than one fixed Lagrangian. The field-amplitude contours are orientation markers, not hard observational bounds.}
  \label{fig:Q0summary}
\end{figure*}

\begin{table*}[t]
  \caption{Representative points along the $\lambda_0=1\,{\rm Mpc}$ trajectory at $\mathcal Z_*=1100$. The magnetic column assumes the optimistic $F_B=f_*=1$ energy-budget conversion.}
  \label{tab:Q0examples}
  \centering
  \begin{ruledtabular}
    \begin{tabular}{cccccc}
      $Q_0$            & $\gamma$                & $z_{\rm lin}$ & $H_*\Delta t$ & $\xi_Q$                 & $B_{0,\rm est}$ [G]     \\
      \hline
      $1\,{\rm TeV}$   & $3.5\!\times\!10^{-38}$ & 199           & 0.136         & $9.0\!\times\!10^{-26}$ & $2.6\!\times\!10^{-18}$ \\
      $4\,{\rm TeV}$   & $8.8\!\times\!10^{-39}$ & 202           & 0.138         & $1.4\!\times\!10^{-24}$ & $1.0\!\times\!10^{-17}$ \\
      $10\,{\rm TeV}$  & $3.5\!\times\!10^{-39}$ & 204           & 0.140         & $9.0\!\times\!10^{-24}$ & $2.6\!\times\!10^{-17}$ \\
      $400\,{\rm TeV}$ & $8.8\!\times\!10^{-41}$ & 213           & 0.146         & $1.4\!\times\!10^{-20}$ & $1.0\!\times\!10^{-15}$ \\
    \end{tabular}
  \end{ruledtabular}
\end{table*}

\subsection{Fixed-$r$ benchmark family}

In most of the calculations we have used the benchmark value
\begin{equation}
  r=3\lambda Q_0^2=7.5.
  \label{eq:app_fixedr}
\end{equation}
Consequently, changing $Q_0$ at fixed $r$ also changes the portal coefficient,
\begin{equation}
  \lambda=\frac{r}{3Q_0^2}=\frac{2.5}{Q_0^2}.
  \label{eq:app_lambdaQ0}
\end{equation}
Therefore, when we vary $Q_0$ at fixed $r$, we are considering a family of theories with the same dimensionless pump, rather than scanning a single fixed Lagrangian. If $\lambda=c/\Lambda^2$ is interpreted as the leading dimension-six coefficient, then
\begin{equation}
  \frac{Q_0}{\Lambda}=\sqrt{\frac{r}{3c}},
\end{equation}
so for $r=7.5$ and $c=1$ the ratio is always $Q_0/\Lambda\simeq1.58$. Raising $Q_0$ does not by itself cure the EFT-control issue.

\subsection{Subdominant energy fraction}

In the case when the condensate mass is negligible, then at the tuning
point of the condensate
\begin{equation}
  \rho_{Q,*}=\frac32\gamma^2Q_0^4.
  \label{eq:app_rhoQ}
\end{equation}
For an externally specified recombination background we define
\begin{equation}
  \xi_Q\equiv\frac{\rho_{Q,*}}{\rho_{\rm tot,*}},
  \qquad
  \rho_{\rm tot,*}=3M_{\rm Pl}^2H_*^2.
  \label{eq:app_xiQ}
\end{equation}
Using $H_*\simeq5.15\times10^{-14}\,{\rm s}^{-1}$ gives $\rho_{\rm tot,*}\simeq2.0\times10^{-2}\,{\rm eV}^4$. No lower bound on $\xi_Q$ is imposed: the source may be extremely subdominant as long as it supplies the desired magnetic energy.

For a target present wavelength of $1\,{\rm Mpc}$,
\cref{eq:gammaQ0Mpc} fixes approximately
\begin{equation}
  \gamma Q_0\simeq3.5\times10^{-26}\,{\rm eV}
  \qquad (\mathcal Z_*=1100).
  \label{eq:app_gammaQ0line}
\end{equation}
Along this line,
\begin{equation}
  \gamma\simeq3.5\times10^{-38}
  \left(\frac{1\,{\rm TeV}}{Q_0}\right),
  \label{eq:app_gamma1Mpc}
\end{equation}
and
\begin{equation}
  \xi_Q\simeq9.0\times10^{-26}
  \left(\frac{Q_0}{1\,{\rm TeV}}\right)^2.
  \label{eq:app_xi1Mpc}
\end{equation}
Thus, a TeV-scale condensate amplitude can be completely consistent with a strongly subdominant source. It should not be interpreted as a benchmark for the dark-matter abundance.

The same wavelength condition also gives a simple form of the condition
under which the condensate mass can be neglected. Since the present
analytic solution requires $m\ll\gamma Q_0$, along the $1\,{\rm Mpc}$ line
one needs roughly
\begin{equation}
  m\ll3.5\times10^{-26}\,{\rm eV},
  \label{eq:app_mass1Mpc}
\end{equation}
independently of the separate value of $Q_0$.

\subsection{Magnetic amplitude along the $1\,{\rm Mpc}$ trajectory}

Combining \cref{eq:B0main} with the $1\,{\rm Mpc}$ condition gives,
for $\mathcal Z_*=1100$,
\begin{equation}
  B_{0,\rm est}\simeq
  2.6\times10^{-18}\,{\rm G}\,
  \sqrt{\frac{F_B}{f_*}}
  \left(\frac{Q_0}{1\,{\rm TeV}}\right).
  \label{eq:app_B1MpcQ0}
\end{equation}
Because of the linear dependence on $Q_0$, a larger source amplitude can compensate for the small coupling required by the wavelength condition. For the maximally optimistic choice $F_B=f_*=1$, $Q_0\simeq4\,{\rm TeV}$ gives a field of order $10^{-17}\,{\rm G}$ in this estimate, while $Q_0\simeq400\,{\rm TeV}$ gives a field of order $10^{-15}\,{\rm G}$. We emphasize that these values are not predictions for the magnetic field. They are only energy-budget benchmarks which help us identify parameter regions worth studying with conductivity and nonlinear effects included. Observational lower and upper limits also depend on the coherence length and on the assumptions used in the analysis. Therefore, the field-amplitude contours below should be regarded only as orientation markers \cite{Durrer:2013pga,Subramanian:2015lua,Vachaspati:2020blt}.

The important point is that $Q_0$ should be regarded as the amplitude of
the source condensate. It is not a substitute for the recombination
temperature or for the dark-matter abundance. Increasing $Q_0$ can
increase the magnetic energy available at a fixed cosmological wavelength
while the condensate still remains extremely subdominant. However, this
does not solve the normalization problem for the ordinary photon, the
effective-theory issue at fixed $r$, or the requirement of a very small
mass in the quartic $1\,{\rm Mpc}$ example.

\bibliography{references}

\end{document}